\documentclass[aps,prb,floatfix,reprint,10pt,superscriptaddress,amsmath,amssymb]{revtex4-2}

\usepackage{graphicx,bm}

\usepackage[colorlinks=true, letterpaper=true, pdfstartview=FitV,
linkcolor=red, citecolor=blue, urlcolor=blue]{hyperref}

\newcommand{\bk}{\bm{k}}

\newcommand{\mc}{\mathcal C}
\newcommand{\mt}{\mathcal T}

\newcommand{\EqualNote}{These authors contributed equally to this work.}
\begin{document}

\title{Majorana Zero Modes on Hopf-Linked Vortex Rings
\texorpdfstring{\\}{ }in Three-Dimensional
\texorpdfstring{$p$}{p}-Wave Superconductors}

\author{Zhicheng Zhang}
\email{zhicheng_zhang1995@pku.edu.cn}
\affiliation{International Center for Quantum Materials and
School of Physics, Peking University, Beijing 100871, China}

\author{Kou-Han Ma}
\thanks{\EqualNote}
\affiliation{International Center for Quantum Materials and
School of Physics, Peking University, Beijing 100871, China}

\author{Xiaolong Lv}

\affiliation{School of Sciences, Guangxi University
of Science and Technology, Liuzhou, Guangxi 545006, China}

\author{Junhua Feng}
\email{fengjh@gxust.edu.cn}

\affiliation{School of Electronic Engineering, Guangxi University
of Science and Technology, Liuzhou, Guangxi 545006, China}

\author{Jun Li}
\email{ljcj007@ysu.edu.cn}

\affiliation{Key Laboratory for Microstructural Material Physics of Hebei Province,
School of Science, Yanshan University, Qinhuangdao 066004, China}

\begin{abstract}

We develop the theory for calculating vortex ring bound states  in three-dimensional superconductors.
Application of the theory to the time-reversal-symmetric Hopf-linked vortex rings in the three-dimensional $p$-wave superconductor verifies the existence of Majorana zero modes (MZMs), which are protected by time-reversal symmetry $\mathcal{T}$.  Interestingly, we find that the time-reversal-symmetry-breaking Hopf-linked vortex rings can also harbour  MZMs, which are protected by a chiral symmetry $\Gamma=-\mathcal{C}C_{2x}\mathcal{T}$. The two MZMs on the same ring have equal chirality,  forbidding
their hybridization. We further consider an additional $s$-wave  singlet pairing term with phase $\delta$. The
splitting of MZMs decreases exponentially with vortex ring size when the chiral symmetry is preserved ($\delta=0$),
whereas a chiral-symmetry-breaking pairing phase ($\delta=\pi/2$) opens a finite gap over the sizes studied, validating the protection of the degenerate MZMs from the chiral symmetry.

\end{abstract}
\makeatletter
\let\OriginalNote\frontmatter@footnote
\def\frontmatter@footnote#1{%
  \global\let\frontmatter@footnote\OriginalNote
  \OriginalNote{\@join{\@separator}{}{\EqualNote}}%
  \textsuperscript{,\,}%
  \OriginalNote{#1}}
\makeatother

\maketitle
\maketitle


\section{Introduction}
The past two decades have witnessed tremendous progress in the fields of topological superconductivity and topological quantum computation. Owing to the  potential applications in quantum
computation, non-Abelian anyons have been searched extensively in all kinds of condensed matter systems ~\cite{read2000paired,kitaev2001unpaired,ivan,
KITAEV20032,RevModPhys.80.1083,Alicea_2012,franz2013majorana}.
Majorana zero modes (MZMs), which obey non-Abelian exchange statistics, are predicted to be trapped in the vortex cores of two-dimensional chiral $p$-wave superconductors~\cite{read2000paired}.
It is found that  there is effective $p$-wave superconductivity on the interface between a topological insulator and an $s$-wave
superconductor~\cite{PhysRevLett.100.096407}.
Since then, the vortex bound states have been studied in superconducting
topological insulators~\cite{zhang2009topological,PhysRevLett.100.096407,PhysRevLett.105.097001,PhysRevB.84.144507,PhysRevLett.109.237009,hor2011superconductivity,zhang2011pressure,PhysRevLett.107.097001,PhysRevLett.114.017001,PhysRevLett.116.257003,PhysRevLett.125.037001,zhang2022bulkvortex,hu2023topological}, iron-based superconductors~\cite{
PhysRevLett.117.047001,PhysRevB.92.115119,PhysRevB.93.115129,qin2019topological,PhysRevLett.129.277001,PhysRevB.103.L140502,wang2018evidence,zhang2018observation,kong2019half,PhysRevB.101.020504,PhysRevLett.122.207001}, and superconducting topological
semimetals~\cite{PhysRevLett.108.140405,BJYang,PhysRevB.88.125427,PhysRevB.85.195320,liu2014stable,PhysRevX.11.021065,zhou2021bulk,PhysRevLett.130.046402,PhysRevB.105.014509,PhysRevLett.123.027003,PhysRevLett.124.257001,PhysRevLett.119.047001,PhysRevLett.122.207001,kobayashi2023crystal,PhysRevB.107.115127,PhysRevLett.107.127205,PhysRevLett.107.186806,PhysRevB.83.205101,nomani2023intrinsic,deng2022pressure,kononov2021superconductivity,PhysRevB.105.174502,tu2022superconductivity,PhysRevMaterials.5.084201,van2020two,PhysRevX.5.011029,huang2015weyl,li2017concurrence,PhysRevB.107.144512,PhysRevB.97.020501,PhysRevLett.118.207002,PhysRevLett.124.257001,zhang2021gapless,PhysRevLett.127.187002,PhysRevLett.130.156402,zhang2026majorana,zhanghu}.

Recently, the so-called 
annular Majorana mode was predicted in  a superconducting topological
insulator ~\cite{annular}. Its wave function peaks on a ring surrounding a
surface vortex, which inspires us to ask whether MZMs can reside on a closed vortex ring in a bulk superconductor. The degenerate  MZMs were shown to exist on a
time-reversal-symmetric (TRS) vortex ring linked with an odd number
of other rings in a three-dimensional $p$-wave superconductor~\cite{qi}. Subsequently, MZMs are predicted to reside on linked vortex rings in superconducting Weyl semimetlas with   a pair-density-wave
\begin{figure}[!htbp]
\includegraphics[scale=0.94]{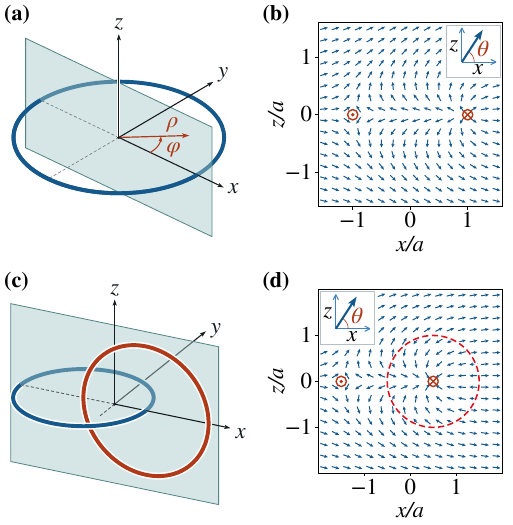}
\caption{
(a) A vortex ring in the $xy$ plane and (b) the corresponding phase on
the shaded $y=0$ section. The arrows specify the phase
angle relative to $+x$. The two intersections have
opposite winding in this section.
(c) The corresponding Hopf link and (d) its phase on the shaded $y=0$ section. The dashed circle in (d) lies in the $y=0$ section. Crossing it changes the phase by $\pi$.
}
\label{geometry}
\end{figure}
state and superconducting Dirac semimetals~\cite{yam,lopes}.
Nonetheless, the previous studies illustated the existence of the MZMs by deriving the effective one-dimensional Majorana theory and  using the topological arguments concerning boundary conditions. The numerical method for calculating the vortex ring bound states of a three-dimensional superconductor based on exact lattice Hamiltonian is still lacking, and the existence of the MZMs on Hopf-linked vortex rings  remains to be verified rigorously.

Methods of generating and observing vortex rings are also proposed theoretically and realized experimentally. In superconductors, theoretical proposals include
current-induced cutting and reconnection of flux
loops~\cite{cut}, Josephson vortex loops~\cite{jose},
and Josephson junction pierced by an insulated
current-carrying wire~\cite{fyhn}.
It is also proposed to generate vortex rings by a current pulse in a
grooved magnetic nanocylinder~\cite{naga}, where the vortex rings
are textures of the magnetization. Experimentally, quantized vortex rings have been
realized in various quantum fluids, including
superfluid helium~\cite{rayfield1964quantized,
tang2023imaging}, Bose-Einstein condensates~\cite{bec},
and superfluid Fermi gases~\cite{ku2016cascade}. Above progress about generating vortex rings also motivates us to explore the vortex ring bound states of three-dimensional superconductors. 

In this article, we make use of the analytical expression of the magnetic vector potential of a vortex ring and perform the integrals to obtain the pairing phase on each lattice site.
We apply our theory to calculate the vortex ring bound states of a three-dimensional TRS $p$-wave superconductor. In a TRS vortex ring, the two equal-spin pairing components acquire opposite phase windings, whereas in a time-reversal-symmetry-breaking (TRSB) vortex ring, all pairing components acquire the same phase winding.
We obtain hlaf-integer-quantized energy levels for the TRS single vortex ring bound states and four nearly degenerate MZMs for the TRS Hopf-linked vortex rings, which is consistent with previous theoretical prediction~\cite{qi}. We further study the  Hopf-linked  TRSB vortex rings bound states, and there are also four MZMs in the spectra.  We realize that the MZMs on the same vortex ring are protected from intraring hybridization by the chiral symmetry $\Gamma=-\mathcal{C}C_{2x}\mathcal{T}$, where $\mathcal{C}$, $C_{2x}$, and $\mathcal{T}$ are charge conjugation, two-fold rotation, and time reversal operations, respectively. To show the protection of the MZMs from the chiral symmetry, we consider an additional $s$-wave singlet pairing term with pairing phase $\delta$. As a result, when the chiral symmetry is preserved ($\delta=0$), the splitting of MZMs decreases exponentially as we increase the vortex ring size. In contrast, a symmetry-breaking pairing phase ($\delta=\pi/2$) opens a finite gap over the vortex ring sizes we study. The comparison between the two cases thus validates numerically the protection of the degenerate MZMs from the chiral symmetry.


\section{Model and construction of vortex rings}

In the Nambu basis
$\Psi_{\bm{k}}=(c_{\bk\uparrow},c_{\bk\downarrow},
c^\dagger_{-\bk\uparrow},c^\dagger_{-\bk\downarrow})^T$,
the Bogoliubov-de Gennes (BdG) Hamiltonian of a three-dimensional TRS $p$-wave superconductor reads
\begin{equation}
 H_0(\bk)=\xi_{\bk}\tau_z+
 \Delta\big(\sin k_{x} \tau_x\sigma_z
 -\sin k_{y}\tau_y-\sin k_{z}\tau_x\sigma_x\big),
 \label{bulk}
\end{equation}
where
$\xi_{\bk}=\sum_j(1-\cos k_j)/m-\mu$,
and $\tau_j$ and $\sigma_j$ denote Pauli matrices in
particle-hole and spin spaces, respectively.
The lattice constant and $\hbar$ are set to unity.
Under the Nambu basis, the particle-hole and time-reversal operations are
$\mc=\tau_x K$ and $\mt=i\sigma_y K$, with $K$ the complex conjugation.

We first
consider a vortex ring of radius $a$ lying in the
$xy$ plane, as shown in Fig.~\ref{geometry}(a).
In the presence of a magnetic vector potential
$\mathbf{A}_{\rm em}$, the momentum operator enters
the Hamiltonian through the minimal coupling
$\mathbf{p}-e\mathbf{A}_{\rm em}$, where $e$ denotes
the signed charge of an electron.
In the thin-flux limit, a gauge transformation of
the vector potential and the quasiparticle wave
function allows us to transfer the vector potential
locally into the phase of the superconducting
pairing outside the vortex core.
The pairing phase can then be obtained by
integrating the vector potential along a path.
The details of the gauge transformation are
presented in Appendix ~\ref{app:phase}.

Interestingly, the magnetic field generated by
a circular current and the magnetic vector
potential associated with a vortex ring obey
mathematically analogous equations.
According to Amp\`ere's law,
$\nabla\times\mathbf{B}=\mu_0\mathbf{J}$,
whereas the magnetic vector potential satisfies
$\nabla\times\mathbf{A}_{\rm em}=\mathbf{B}$.
Upon replacing the circular current with a magnetic flux
along the same ring, one can directly obtain the vector potential
of a vortex ring from the analytical expression
for the magnetic field of a circular current
loop~\cite{simpson}. In cylindrical coordinates $(\rho,\phi,z)$,
the nonvanishing components of the normalized
vector potential
$\mathbf{A}=-2e\mathbf{A}_{\rm em}/\hbar$
for a singly quantized vortex ring with the
chosen orientation are given by
\begin{align}
 A_{\rho}
 &=
 \frac{z}{\rho\sqrt{D_+}}
 \left[
 \frac{a^2+\rho^2+z^2}{D_-}E(k^2)
 -K(k^2)
 \right],
 \nonumber\\
 A_z
 &=
 \frac{1}{\sqrt{D_+}}
 \left[
 \frac{a^2-\rho^2-z^2}{D_-}E(k^2)
 +K(k^2)
 \right],
 \label{elliptic}
\end{align}
where $D_{\pm}=(a\pm\rho)^2+z^2$,
$k^2=4a\rho/D_+$, and $K(k^2)$ and $E(k^2)$
are the complete elliptic integrals of the
first and second kinds, respectively.
The azimuthal component $A_{\phi}$ vanishes
due to rotational symmetry.

Once the vector potential is obtained, the
superconducting pairing phase at an arbitrary
position $\mathbf{r}$ can be calculated through
the line integral (Appendix ~\ref{app:phase})
\begin{equation}
 \theta(\mathbf{r})=
 \theta(\mathbf{r}_0)+
 \int_{\mathbf{r}_0}^{\mathbf{r}}
 \mathbf{A}(\mathbf{l})\cdot d\mathbf{l}
 \quad (\mathrm{mod}\ 2\pi).
 \label{phase}
\end{equation}
We choose a reference point $\mathbf{r}_0$
outside the vortex ring and set
$\theta(\mathbf{r}_0)=0$.
The pairing phases at other positions are
then obtained by numerical integration.
Since the circulation of $\mathbf{A}$ around
the vortex core is quantized in units of $2\pi$,
the resulting phase factor $e^{i\theta(\mathbf{r})}$
is independent of the integration path.
Figure~\ref{geometry}(b) shows the resulting
distribution of the superconducting phase on
the $xz$ plane at $y=0$. Owing to the rotational symmetry of the vortex
ring, its superconducting phase can be expressed
as a function $f(\rho,z)$.
As shown in
Fig.~\ref{geometry}(c), for two Hopf-linked vortex rings lying in the
$xy$ and $xz$ planes and centered at $(-b,0,0)$
and $(b,0,0)$, respectively, the total pairing phase
is given by
\begin{align}
 \theta(\mathbf{r})={}&
 f\big(\sqrt{(x+b)^2+y^2},z\big)
 \nonumber\\
 &+f\big(\sqrt{(x-b)^2+z^2},-y\big),
 \label{link}
\end{align}
where $b=a/2$.
The corresponding distribution of the
superconducting phase on the $xz$ plane
is presented in Fig.~\ref{geometry}(d).

The pairing term in Eq.~(\ref{bulk}) is $\bm{k}$-dependent, so the corresponding pairing term in real space is not on-site. Instead, the real-space pairing term connects the site at $\bm{r}$ and the adjacent site at $\bm{r}+\bm{e}_{j}$, where $\bm{e}_{j}$ is the lattice vector, and $j=x,y, z$. Let $D_j$ be the upper-right $2\times2$ blocks of the $4\times4$ pairing terms. Explicitly,
$(D_x,D_y,D_z)=\Delta(\sigma_z,i\sigma_0,-\sigma_x)/(2i)$.
We can attach the pairing terms with the phases decribing the TRS vortex ring or the TRSB vortex ring.  
\begin{equation}
 D_j\longrightarrow
 \begin{cases}
 U D_j U^T,\quad U=e^{i\theta\sigma_z/2},
 &\text{TRS vortex},\\
 e^{i\theta}D_j,
 &\text{TRSB vortex}.
 \end{cases}
 \label{pairs}
\end{equation}
In Eq.~(\ref{pairs}), the reverse pairing block is minus
the transpose, as required by Fermi statistics. For a TRS vortex the two equal-spin
components acquire opposite phases $e^{\pm i\theta}$.
The opposite-spin component on the $z$ bond is unchanged.
For a TRSB vortex all three components acquire the same phase.

To calculate the vortex ring bound states of three-dimensional $p$-wave superconductors, we perform open-boundary-condition calculations of the model Eq.~(\ref{bulk}) and attach the phases describing the TRS or TRSB vortex rings to the pairing terms. We consider the lattice with size $N\times N\times N_z$. We take $m=1$, $\mu=1.5$, and $\Delta=0.8$
throughout this article. Under these parameter settings, the model lies in the topological superconductor region with a finite bulk gap and gapless surface states, which are essential for the appearance of MZMs on the Hopf-linked vortex rings.


\section{TRS vortex rings}

\begin{figure}[!htbp]
    \centering
\includegraphics[width=0.94\columnwidth]{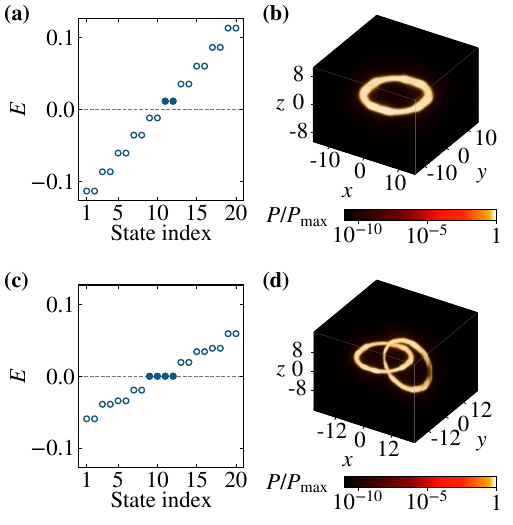}
    \caption{
    (a) Bound-state spectrum of a single TRS vortex
    ring and (b) the probability density averaged
    over the lowest positive-energy Kramers pair,
    indicated by the filled circles in (a).
    (c) Bound-state spectrum of two Hopf-linked
    TRS vortex rings and (d) the probability density
    averaged over the four nearly degenerate MZMs,
    indicated by the filled circles in (c).
    The parameters are $(N,N_z,a)=(30,22,8)$
    for (a) and (b), and $(N,N_z,a)=(44,34,10)$
    for (c) and (d).
    The horizontal dashed lines denote $E=0$.
    The color bars represent the normalized
    probability density $P/P_{\mathrm{max}}$
    on a logarithmic scale.
    }
    \label{spin}
\end{figure}

We first investigate the bound states of TRS vortex
rings. Figure~\ref{spin}(a) shows the 20 eigenenergies
closest to zero for a single vortex ring lying in the
$xy$ plane. Each energy level is doubly degenerate
owing to time-reversal symmetry with
$\mathcal{T}^{2}=-1$. Interestingly, the low-energy
bound states exhibit an approximately equally spaced
half-integer-quantized spectrum,
with the first three positive eigenenergies satisfying
$E_1:E_2:E_3\simeq 1:3:5$.
Figure~\ref{spin}(b) shows the spatial distribution of
the probability density averaged over the lowest
positive-energy Kramers pair, indicated by the filled
circles in Fig.~\ref{spin}(a). The wave functions are
well localized around the vortex ring.
The bound-state spectrum changes substantially when
another TRS vortex ring is introduced to form a Hopf
link. As shown in Fig.~\ref{spin}(c), four nearly
degenerate MZMs emerge inside the excitation gap.
Their energies are more than two orders of magnitude
smaller than the lowest positive excitation energy
outside the zero-mode subspace.
Figure~\ref{spin}(d) shows the probability density
averaged over the four near-zero-energy states,
indicated by the filled circles in
Fig.~\ref{spin}(c). The wave functions are distributed
along both vortex rings. These results provide
numerical evidence for the MZMs predicted on linked
TRS vortex rings~\cite{qi}.

To understand the origin of the half-integer-quantized
spectrum and the emergence of MZMs, we first consider
a straight TRS vortex line along the $z$ direction.
At $k_z=0$, the BdG Hamiltonian decouples into two
time-reversed spin sectors, corresponding to two
chiral $p$-wave superconductors with opposite
chiralities and opposite vortex windings.
Each sector supports one MZM in the vortex core.
Projecting the $k_z$-dependent term onto the two
MZMs yields a pair of counterpropagating Majorana
modes with linear dispersions
$E_{\pm}(k_z)\simeq\pm v_z k_z$ near $k_z=0$
(Appendix~\ref{SM_TRS}).

When the vortex line is bent into a ring of
circumference $L$, the local frame of the
Majorana modes undergoes a $2\pi$ rotation
upon traversing the ring once. Owing to their
spinor nature, the local Majorana wave functions
acquire a geometrical phase of $\pi$.
Consequently, the Majorana envelope functions
obey an antiperiodic boundary condition.
For a vortex ring linked with another TRS vortex
ring, an additional phase of $\pi$ is acquired
owing to the phase winding of the latter.
The boundary condition is therefore given by
\begin{equation}
    \psi(s+L)=(-1)^{1+\ell}\psi(s),
    \label{boundary}
\end{equation}
where $s$ denotes the arc length along the vortex
ring and $\ell$ is the linking number.
The low-energy spectrum follows as
\begin{equation}
    E_{n,\pm}\simeq
    \pm\frac{2\pi v}{L}
    \left(n+\frac{1-\ell}{2}\right),
    \quad n\in\mathbb{Z},
    \label{quant}
\end{equation}
where $v$ is the effective velocity of the Majorana
modes along the ring. For a single vortex ring
($\ell=0$), Eq.~(\ref{quant}) yields a
half-integer-quantized spectrum, consistent with
Fig.~\ref{spin}(a). For two Hopf-linked vortex
rings ($\ell=1$), the two phases of $\pi$ cancel
each other, restoring the periodic boundary
condition. The $n=0$ states then give rise to
two MZMs on each vortex ring.

The two MZMs on the same vortex ring constitute
a Majorana Kramers pair (MKP).
Denoting the corresponding Majorana operators by
$\gamma_1$ and $\gamma_2$, we have
\begin{equation}
    \mathcal{T}\gamma_1\mathcal{T}^{-1}
    =\gamma_2,\qquad
    \mathcal{T}\gamma_2\mathcal{T}^{-1}
    =-\gamma_1.
    \label{MKP}
\end{equation}
Since $\mathcal{T}$ is antiunitary, the
hybridization term transforms as
\begin{equation}
    \mathcal{T}(i\gamma_1\gamma_2)
    \mathcal{T}^{-1}
    =-i\gamma_1\gamma_2.
    \label{TRSprotection}
\end{equation}
Therefore, time-reversal symmetry forbids the
hybridization between the two MZMs on the same
vortex ring. While the linking topology allows
the zero-momentum states, time-reversal symmetry
protects their degeneracy at zero energy.
The hybridization between MZMs on different
vortex rings remains allowed, accounting for
the small energy splitting in Fig.~\ref{spin}(c).
This splitting vanishes in the limit of negligible
overlap between the two rings.


\section{TRSB vortex rings}
\label{sec:TRSB}

\begin{figure}[!htbp]
 \centering
\includegraphics[width=0.94\columnwidth]{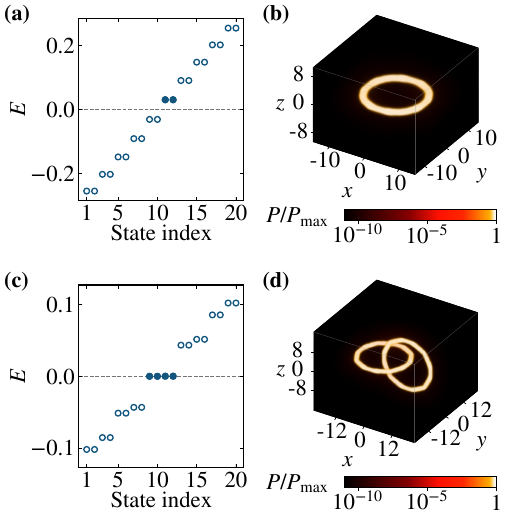}
\caption{
TRSB vortex rings.
(a) Bound-state spectrum of a single vortex
ring and (b) the probability density averaged
over the two lowest positive-energy states.
(c) Bound-state spectrum of two Hopf-linked
vortex rings and (d) the probability density
averaged over the four near-zero-energy states.
The filled circles in (a) and (c) indicate
the states used to calculate the corresponding
probability densities.
The lattice sizes and vortex-ring radii are
$(N,N_z,a)=(30,22,8)$ in (a),(b) and
$(44,34,10)$ in (c),(d).
The remaining parameters and plotting
conventions are the same as those in
Fig.~\ref{spin}.
}
\label{charge}
\end{figure}

We next investigate the bound states of TRSB
vortex rings, where all pairing components
acquire the same superconducting phase winding.
Although time-reversal symmetry is broken,
the low-energy bound states of a single TRSB
vortex ring still exhibit an approximately
equally spaced half-integer-quantized spectrum
[Fig.~\ref{charge}(a)].
Interestingly, each energy level remains
exactly doubly degenerate.
Figure~\ref{charge}(b) shows the probability
density averaged over the two lowest
positive-energy states, indicated by the
filled circles in Fig.~\ref{charge}(a).
The wave functions are localized along the
circumference of the vortex ring.
More remarkably, four nearly degenerate MZMs
emerge when the two TRSB vortex rings form
a Hopf link [Fig.~\ref{charge}(c)].
The probability density averaged over the
four near-zero-energy states, indicated by
the filled circles in Fig.~\ref{charge}(c),
is distributed along both vortex rings
[Fig.~\ref{charge}(d)].
In contrast to the TRS case, the two lowest
positive eigenenergies are slightly different,
although their difference cannot be resolved
on the scale of Fig.~\ref{charge}(c).

The essential ingredients for the
half-integer-quantized spectrum of a single
vortex ring are the approximately linear
dispersion of the counterpropagating Majorana
modes and the geometrical phase of $\pi$
acquired by the local Majorana basis upon
traversing the vortex ring once.
Both ingredients survive in the TRSB vortex
configuration considered here.
For a straight TRSB vortex line along the
$z$ direction, the BdG Hamiltonian at $k_z=0$
decouples into two chiral $p$-wave
superconductors with opposite pairing
chiralities and identical vortex windings.
Each spin sector supports an MZM in the
vortex core. Treating the longitudinal
pairing term as a perturbation gives two
linearly dispersing Majorana branches
(Appendix~\ref{SM_TRSB}).
Furthermore, the TRSB vortex phase preserves
the rotational covariance of the continuum
Hamiltonian about the $z$ axis for a circular
vortex ring in the $xy$ plane.
The local Majorana basis therefore acquires
the same geometrical phase of $\pi$ as in
the TRS case, accounting for the
half-integer-quantized spectrum in
Fig.~\ref{charge}(a).

For two Hopf-linked TRSB vortex rings,
the superconducting phase generated by one
ring winds by $2\pi$ along the other.
The corresponding gauge transformation in
Nambu space satisfies
\begin{equation}
    \mathcal{U}(\theta+2\pi)
    =-\mathcal{U}(\theta),\qquad
    \mathcal{U}(\theta)=e^{i\tau_z\theta/2}.
    \label{TRSBphase}
\end{equation}
The additional phase of $\pi$ compensates
for the geometrical phase, restoring the
periodic boundary condition~\cite{qi}.
Consequently, the boundary condition in
Eq.~(\ref{boundary}) remains unchanged,
and Eq.~(\ref{quant}) accounts for the
low-energy spectra of both TRS and TRSB
vortex rings in the absence of a mass term
coupling the two counterpropagating Majorana
modes. For the Hopf link, the periodic
boundary condition allows zero-momentum
states, giving rise to the four MZMs in
Fig.~\ref{charge}(c) in the limit of
negligible interring hybridization.

We now turn to the origin of the exact double
degeneracy in Fig.~\ref{charge}(a).
Since time-reversal symmetry is broken,
Kramers' theorem no longer applies.
For a single vortex ring centered at the
origin in the $xy$ plane, the superconducting
phase $\theta(\mathbf r)=f(\rho,z)$ is
invariant under the reflections
$x\rightarrow-x$ and $y\rightarrow-y$.
The corresponding BdG Hamiltonian possesses
two mirror symmetries
\begin{equation}
    M_x=\sigma_x\mathcal{P}_x,\qquad
    M_y=\tau_z\sigma_y\mathcal{P}_y,
    \label{mirrors}
\end{equation}
where $\mathcal{P}_j$ reverses the $j$
coordinate while leaving the other two
coordinates unchanged.
These two mirror operators satisfy
\begin{equation}
    [H,M_x]=[H,M_y]=0,\qquad
    \{M_x,M_y\}=0.
    \label{mirroralgebra}
\end{equation}
We can therefore choose a simultaneous
eigenstate $|\psi\rangle$ of $H$ and $M_x$
with eigenvalues $E$ and $\lambda_x=\pm1$,
respectively. It follows from
Eq.~(\ref{mirroralgebra}) that
\begin{equation}
\begin{aligned}
    H M_y|\psi\rangle
    &=E M_y|\psi\rangle,\\
    M_xM_y|\psi\rangle
    &=-\lambda_x M_y|\psi\rangle.
\end{aligned}
\label{mirrorpartner}
\end{equation}
Thus, $|\psi\rangle$ and $M_y|\psi\rangle$
have identical energies and opposite mirror
eigenvalues. Since $M_x$ is Hermitian,
the two states are orthogonal.
The coexistence of the two anticommuting
mirror symmetries therefore guarantees the
double degeneracy of the bound-state spectrum
in Fig.~\ref{charge}(a).
The Hopf-linked vortex configuration breaks
this pair of mirror symmetries, lifting the
degeneracy in general.
An important question then arises as to
what symmetry protects the MZMs on
Hopf-linked TRSB vortex rings.


\section{Chiral symmetry protection of
Majorana zero modes}
\label{sec:chiral}
\begin{figure}[!htbp]
 \centering
\includegraphics[width=0.94\columnwidth]{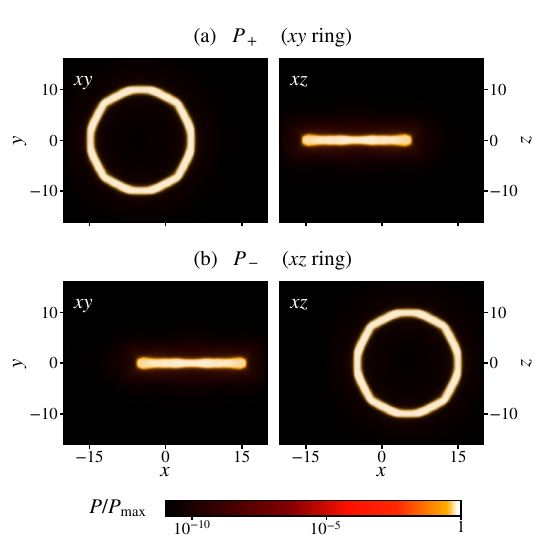}
\caption{
Chirality-resolved probability densities of
the MZMs on Hopf-linked TRSB vortex rings.
(a) Summed probability density of the two
positive-chirality MZMs.
(b) Corresponding probability density of the
two negative-chirality MZMs.
The left and right columns show the $xy$
and $xz$ views, respectively.
The parameters are identical to those in
Fig.~\ref{charge}(c).
All panels share a common logarithmic color
scale.
}
\label{fig:chirality}
\end{figure}

Although time-reversal symmetry and the two
mirror symmetries discussed in
Sec.~\ref{sec:TRSB} are broken, the
Hopf-linked TRSB vortex configuration
preserves a magnetic rotation symmetry.
Let $R_x$ denote the spatial rotation by
$\pi$ about the $x$ axis,
$R_x:(x,y,z)\rightarrow(x,-y,-z)$.
Both vortex rings are mapped onto themselves
under this rotation.
It follows from Eq.~(\ref{link}) that
\begin{equation}
    e^{i\theta(R_x\mathbf r)}
    =e^{-i\theta(\mathbf r)}.
    \label{phaseconjugation}
\end{equation}
Since time reversal also reverses the vortex
winding, the combined operation
$\mathcal{S}=C_{2x}\mathcal{T}$, where
$C_{2x}=-i\tau_z\sigma_xR_x$, preserves
the BdG Hamiltonian and satisfies
$\mathcal{S}^2=+1$.
A similar magnetic rotation symmetry plays
an important role in protecting MZMs in
vortices of superfluid $^3$He-B~\cite{mag}.
Combining $\mathcal{S}$ with particle-hole
symmetry $\mathcal{C}$, we obtain the chiral
symmetry $\Gamma=-\mathcal{C}\mathcal{S}$,
\begin{equation}
    \Gamma=\tau_y\sigma_zR_x,\quad
    \Gamma^2=1,\quad
    \{\Gamma,H\}=0.
    \label{chiral}
\end{equation}
Since $\Gamma$ anticommutes with $H$, it
maps an eigenstate of energy $E$ onto an
eigenstate of energy $-E$.
At zero energy, the eigenstates can be
chosen as simultaneous eigenstates of $H$
and $\Gamma$ with chirality $\lambda=\pm1$.

To determine the chiralities of the four MZMs
in Fig.~\ref{charge}(c), we project $\Gamma$
onto the four-dimensional low-energy subspace
$\mathcal L$ spanned by the four eigenstates
closest to zero energy,
\begin{equation}
    \Gamma_{\mathcal L}=V^\dagger\Gamma V,
    \label{projectGamma}
\end{equation}
where $V=(\Psi_{E_1},\Psi_{E_2},
\Psi_{-E_1},\Psi_{-E_2})$, and $E_1$ and
$E_2$ denote the two lowest positive
eigenenergies.
Diagonalizing $\Gamma_{\mathcal L}$, we
obtain two states with positive chirality
and two states with negative chirality.
The corresponding real-space wave functions
$\psi_{\lambda,i}$ ($\lambda=\pm1$, $i=1,2$)
are reconstructed as linear combinations
of the four energy eigenstates
(Appendix~\ref{SM_TRSB}).
To investigate their spatial distributions,
we calculate the summed probability density
within each chirality sector,
\begin{equation}
    P_\lambda(\mathbf r)=
    \sum_{i=1}^{2}
    \psi_{\lambda,i}^{\dagger}(\mathbf r)
    \psi_{\lambda,i}(\mathbf r).
    \label{chiraldensity}
\end{equation}
The probability density $P_\lambda(\mathbf r)$
is invariant under arbitrary unitary
transformations within the corresponding
chirality subspace.
Interestingly, the two positive-chirality
MZMs are localized on the vortex ring in
the $xy$ plane [Fig.~\ref{fig:chirality}(a)],
whereas the two negative-chirality MZMs are
localized on the vortex ring in the $xz$
plane [Fig.~\ref{fig:chirality}(b)].
The numerical results show that more than
$99.9\%$ of the probability weight of each
chirality sector is concentrated in the
region closer to the corresponding vortex
ring. Thus, the two MZMs on the same vortex
ring possess identical chirality, while
those on different vortex rings possess
opposite chiralities.

The identical chirality of the two MZMs on
each vortex ring is crucial for their
stability against hybridization.
For a perturbation $V'$ preserving chiral
symmetry, namely, $\{\Gamma,V'\}=0$, the
matrix element between two chirality
eigenstates satisfies
\begin{equation}
\begin{aligned}
\langle\psi_i|V'|\psi_j\rangle
&=-\langle\psi_i|\Gamma V'\Gamma|\psi_j\rangle\\
&=-\lambda_i\lambda_j
\langle\psi_i|V'|\psi_j\rangle,
\end{aligned}
\label{selection}
\end{equation}
where $\Gamma|\psi_i\rangle
=\lambda_i|\psi_i\rangle$.
It follows immediately that the matrix
element vanishes for $\lambda_i=\lambda_j$.
Consequently, chiral symmetry forbids
intraring hybridization between the two
MZMs on the same vortex ring.
In the limit of negligible interring overlap,
the corresponding chiral indices
$\nu=n_+-n_-$ are $+2$ and $-2$ for the
two vortex rings, respectively, where
$n_\pm$ denotes the number of MZMs with
chirality $\pm1$.
Hybridization between MZMs on different
vortex rings is allowed owing to their
opposite chiralities, but is exponentially
suppressed with increasing separation
between the vortex cores.
Furthermore, chiral symmetry does not
enforce the double degeneracy of finite-energy
eigenstates. The two distinct interring
hybridization energies account for the
small difference between the two positive
eigenenergies closest to zero in
Fig.~\ref{charge}(c)
(Appendix~\ref{SM_TRSB}).

\begin{figure}[!htbp]
 \centering
\includegraphics[width=0.94\columnwidth]{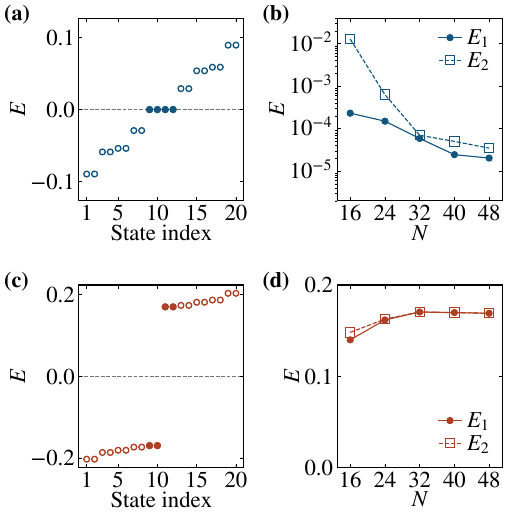}
\caption{
Chiral symmetry protection of MZMs on
Hopf-linked TRSB vortex rings.
(a),(c) Bound-state spectra in the presence
of an additional $s$-wave spin-singlet
pairing with $\Delta_s=0.25$ and relative
phases $\delta=0$ and $\pi/2$, respectively.
The lattice size is $44\times44\times34$,
and the vortex-ring radius is $a=10$ with
$b=a/2$.
(b),(d) Finite-size scaling of the two lowest
positive eigenenergies $E_1$ and $E_2$ for
the corresponding pairing phases, with
$N_z=3N/4$, $a=N/4$, and $b=a/2$.
The vertical axes in (b) and (d) are plotted
on logarithmic and linear scales, respectively.
}
\label{test}
\end{figure}

To further demonstrate the chiral symmetry
protection of the MZMs, we introduce an
additional onsite $s$-wave spin-singlet
pairing with amplitude $\Delta_s$ and
relative phase $\delta$,
\begin{equation}
\begin{aligned}
    D_s(\mathbf r)
    &=\Delta_s e^{i[\theta(\mathbf r)+\delta]}
    i\sigma_y,\\
    V_\delta(\mathbf r)
    &=
    \begin{pmatrix}
    0&D_s(\mathbf r)\\
    D_s^\dagger(\mathbf r)&0
    \end{pmatrix}.
\end{aligned}
\label{singlet}
\end{equation}
Using Eqs.~(\ref{phaseconjugation}) and
(\ref{chiral}), we obtain
\begin{equation}
    \Gamma V_\delta\Gamma^{-1}=-V_{-\delta}.
    \label{singletsymmetry}
\end{equation}
Therefore, the additional $s$-wave pairing
preserves chiral symmetry for $\delta=0$
and breaks it for $\delta=\pi/2$.
By tuning the relative pairing phase while
keeping the pairing amplitude fixed, we can
directly investigate the role of chiral
symmetry in protecting the MZMs without
changing the vortex-ring geometry or the
linking number.

Figure~\ref{test} shows the bound-state
spectra and the finite-size scaling of the
two lowest positive eigenenergies in the
presence of the additional $s$-wave pairing
with $\Delta_s=0.25$.
For $\delta=0$, the four MZMs remain close
to zero energy [Fig.~\ref{test}(a)].
To investigate the finite-size splitting,
we simultaneously increase the lattice size
and the vortex-ring radius with $N_z=3N/4$,
$a=N/4$, and $b=a/2$.
Both $E_1$ and $E_2$ decrease rapidly with
increasing vortex-ring radius and separation
[Fig.~\ref{test}(b)], consistent with the
exponential suppression of interring
hybridization.
In contrast, for $\delta=\pi/2$, a finite
excitation gap opens in the bound-state
spectrum [Fig.~\ref{test}(c)].
Both $E_1$ and $E_2$ approach a finite
value of approximately $0.17$ and remain
nearly unchanged for the largest lattice
sizes studied [Fig.~\ref{test}(d)].
In this case, the breaking of chiral symmetry
allows the two MZMs on the same vortex ring
to hybridize, producing a finite gap even
when the interring overlap is negligible.
These results provide numerical evidence
for the chiral symmetry protection of the
MZMs on Hopf-linked TRSB vortex rings.

\section{Summary and discussion}
In summary, we have developed a numerical approach
for calculating the bound states of vortex rings
in three-dimensional $p$-wave superconductors.
Both TRS and TRSB single vortex rings exhibit
approximately equally spaced half-integer-quantized
low-energy spectra. The double degeneracy of the
bound states is protected by time-reversal symmetry
for TRS vortex rings and by two anticommuting
mirror symmetries for TRSB vortex rings.
Upon forming a Hopf link, the additional phase
of $\pi$ induced by vortex linking restores the
periodic boundary condition of the Majorana modes.
We numerically verify the emergence of an MKP on
each Hopf-linked TRS vortex ring, as previously
predicted~\cite{qi}. More remarkably, we find
that Hopf-linked TRSB vortex rings can also
harbor four MZMs. The two MZMs on the same
vortex ring possess identical chirality, and
their hybridization is forbidden by the chiral
symmetry $\Gamma=\mathcal{C}C_{2x}\mathcal{T}$. In both cases, the
interring hybridization is exponentially
suppressed with increasing separation between
the vortex cores. By introducing an additional
$s$-wave spin-singlet pairing with different
relative phases, we further demonstrate the
chiral symmetry protection of the MZMs on
Hopf-linked TRSB vortex rings.

The B phase of superfluid $^3$He provides a
natural platform for investigating vortex-ring
bound states owing to its fully gapped spin-triplet
$p$-wave pairing. Both mass and spin vortices are
allowed by its order-parameter manifold
$U(1)\times SO(3)$. Composite spin-mass vortices
have been experimentally observed in superfluid
$^3$He-B~\cite{spin}. The TRS and TRSB vortex
rings considered here correspond to closed spin
and mass vortices, respectively. In electronic
systems, Cu$_x$Bi$_2$Se$_3$ is a promising
candidate for investigating vortex-ring bound
states. Fu and Berg proposed a fully gapped,
time-reversal-invariant odd-parity superconducting
state belonging to the $A_{1u}$ representation
in Cu$_x$Bi$_2$Se$_3$~\cite{PhysRevLett.105.097001}. Furthermore,
the $D_{3d}$ crystal point group of
Cu$_x$Bi$_2$Se$_3$ contains in-plane twofold
rotation axes. 
When the common rotation axis of the Hopf-linked
vortex rings coincides with a crystalline
twofold axis, both time reversal and the
twofold rotation reverse the vortex winding.
Their combined operation
$\mathcal{S}=C_{2x}\mathcal{T}$ can therefore
remain a symmetry of the vortex Hamiltonian,
providing a possible mechanism for the chiral
protection of the MZMs.
However, nuclear magnetic resonance and
specific-heat measurements have also provided
evidence for nematic superconductivity in
Cu$_x$Bi$_2$Se$_3$~\cite{Matano2016,Yonezawa2017}.
Whether the proposed vortex-ring MZMs survive
in the nematic superconducting state deserves
further investigation.

An interesting question is whether the MKPs
on linked TRS vortex rings can exhibit
non-Abelian loop braiding. Following the
proposal of three-loop braiding in topological
superconductors~\cite{PhysRevLett.118.207002},
one may consider two TRS vortex rings both
linked with a common third vortex ring.
Each of the two mobile vortex rings then
hosts an MKP owing to its odd linking number.
Compared with the braiding
of individual MZMs, the braiding of MKPs
requires further consideration of the
possible local mixing between Kramers
partners during the adiabatic
evolution~\cite{braid}. Whether topologically
protected non-Abelian loop braiding can be
realized in such a time-reversal-invariant
system remains an interesting subject for
future investigation.


\section*{ACKNOWLEDGEMENTS}

We thank Bao-Zong Wang and Professor Xiong-Jun Liu
sincerely for helpful discussions.
Junhua Feng is supported by the Guangxi Natural Science Foundation (Grant No. 2025GXNSFBA069010),
and the National Natural Science Foundation of China (Grant No. 12565011).

\section*{Data Availability}

The MATLAB codes used to calculate the bound
states of TRS and TRSB vortex rings in
Figs.~2--5 are publicly available in the
GitHub repository~\cite{ZhangVortex2026}.
The numerical data underlying the figures
are available from the corresponding authors
upon reasonable request.


\appendix

\section{Superconducting phase of a vortex ring}
\label{app:phase}

Consider a vortex ring $C$ of radius $a$ in the $xy$ plane.
The azimuthal angle $\phi$ labels points along the ring.
The phase $\theta$ winds by $2\pi$ on a small contour
encircling the core in a plane transverse to the ring.


Let $e<0$ denote the electron charge.
For a local pairing potential, the Bogoliubov--de Gennes
equation reads
\begin{equation}
\begin{pmatrix}
h_e & \Delta\\
\Delta^* & -h_e^*
\end{pmatrix}
\binom{u_n}{v_n}
=
E_n\binom{u_n}{v_n},
\quad
h_e=
\frac{(\mathbf p-e\mathbf A_{\rm em})^2}{2m}-\mu ,
\label{SM:BdG}
\end{equation}
where $\mathbf p=-i\hbar\nabla$.
Under a static gauge transformation,
\begin{align}
\mathbf A'_{\rm em}
&=\mathbf A_{\rm em}+\nabla\chi,
\nonumber\\
u'_n
&=e^{ie\chi/\hbar}u_n,\quad
v'_n=e^{-ie\chi/\hbar}v_n,
\nonumber\\
\Delta'
&=e^{2ie\chi/\hbar}\Delta .
\label{SM:gauge}
\end{align}
The factor of two follows from the opposite gauge phases
of the electron and hole amplitudes.

We confine one flux quantum $\Phi_0=h/(2|e|)$ to an
ideal thin filament.
On any simply connected patch outside the filament,
we can choose $\nabla\chi=-\mathbf A_{\rm em}$
to make $\mathbf A'_{\rm em}$ vanish.
The phase added to the pairing potential then satisfies
\begin{equation}
\theta=\frac{2e\chi}{\hbar},
\qquad
\nabla\theta=
-\frac{2e}{\hbar}\mathbf A_{\rm em}
\equiv\mathbf A .
\label{grad}
\end{equation}
Here $\mathbf A$ has units of inverse length.
On a circuit linking the filament once,
$e^{i\theta/2}$ changes sign.
A global gauge transformation must retain this sign
in the quasiparticle boundary conditions.
In the lattice model we use Eq.~(\ref{grad}) to
construct a pairing texture and neglect orbital
coupling and magnetic screening.


Define the oriented line distribution
\begin{equation}
\mathbf F_C(\mathbf r)
=
\oint_C d\bm\ell'\,
\delta^{(3)}(\mathbf r-\mathbf r').
\label{SM:filament}
\end{equation}
For a current $I$ along $C$, the magnetic field
$\mathbf B_I$ obeys Amp\`ere's law.
For a flux filament along $C$, the magnetic field is
$\mathbf B_v=\Phi_0\mathbf F_C$.
Thus
\begin{align}
\nabla\times\mathbf B_I
&=\mu_0 I\mathbf F_C,
\nonumber\\
\nabla\times\mathbf A_{\rm em}
&=\Phi_0\mathbf F_C .
\label{SM:Maxwell}
\end{align}
In the Coulomb gauge both fields on the left are
divergence free.
With both vanishing at infinity,
$\mathbf A_{\rm em}=\Phi_0\mathbf B_I/(\mu_0 I)$.
The Biot--Savart law therefore gives
\begin{equation}
\mathbf A(\mathbf r)
=
\frac12\oint_C
\frac{d\bm\ell'\times(\mathbf r-\mathbf r')}
{|\mathbf r-\mathbf r'|^3}.
\label{SM:BiotSavart}
\end{equation}
Setting $\mathbf r'=a(\cos\varphi,\sin\varphi,0)$
and $\mathbf r=(\rho,0,z)$, we obtain $A_\phi=0$
and~\cite{simpson}
\begin{align}
A_\rho
&=
\frac{z}{\rho\sqrt{D_+}}
\left[
\frac{a^2+\rho^2+z^2}{D_-}E(q)-K(q)
\right],
\nonumber\\
A_z
&=
\frac{1}{\sqrt{D_+}}
\left[
\frac{a^2-\rho^2-z^2}{D_-}E(q)+K(q)
\right],
\label{SM:elliptic}
\end{align}
where $D_\pm=(a\pm\rho)^2+z^2$ and $q=4a\rho/D_+$.
Here $K$ and $E$ are complete elliptic integrals of
the first and second kinds with parameter $q=k^2$.
At $\rho=0$, $A_\rho=0$ and
$A_z=\pi a^2/(a^2+z^2)^{3/2}$.


For a path $S$ from $\mathbf r_0$ to $\mathbf r$
avoiding the core, we evaluate
\begin{equation}
\theta(\mathbf r)
=
\theta(\mathbf r_0)+
\int_S\mathbf A\cdot d\bm\ell
\pmod{2\pi}.
\label{SM:phase}
\end{equation}
Two such paths form a closed contour
$L=S_1\cup(-S_2)$.
By Stokes' theorem,
\begin{equation}
\theta_1-\theta_2
=
\oint_L\mathbf A\cdot d\bm\ell
=
2\pi\,\mathrm{Lk}(L,C),
\label{SM:path}
\end{equation}
where $\mathrm{Lk}(L,C)$ is the oriented linking
number.
Hence both paths yield the same $e^{i\theta}$.

In the $\rho z$ plane, $A_\rho(\rho,0)=0$ away
from the core.
The phase is therefore constant on either side
of $(a,0)$ along $z=0$.
Reflection across this plane divides the $2\pi$
circulation around the core equally between two
semicircles.
The two constants thus differ by $\pi$ modulo
$2\pi$.
In lattice units we choose the starting point
and phase as
\begin{equation}
(\rho_0,z_0,\theta_0)=
\begin{cases}
(a+1/2,0,0),&\rho>a,\\
(a-1/2,0,-\pi),&\rho\leq a .
\end{cases}
\label{SM:reference}
\end{equation}
This choice keeps the straight integration path
away from the singularity for every target off
the core.
Writing
$\mathbf d=(\rho-\rho_0,z-z_0)$
and
$\mathbf s_j=(\rho_0,z_0)+j\mathbf d/M$,
we evaluate
\begin{equation}
f(\rho,z)
\simeq
\theta_0+\frac1M
\sum_{j=0}^{M-1}
(A_\rho,A_z)(\mathbf s_j)\cdot\mathbf d
\label{SM:numerical}
\end{equation}
with $M=1117$ left-endpoint samples.
For the Hopf link in Fig.~\ref{geometry}(c),
we translate and rotate the single-ring phase
to obtain
\begin{align}
\theta(\mathbf r)
={}&
f\big(\sqrt{(x+b)^2+y^2},z\big)
\nonumber\\
&+
f\big(\sqrt{(x-b)^2+z^2},-y\big),
\qquad b=a/2 .
\label{SM:linked}
\end{align}
For an isolated centered ring we use
$f(\sqrt{x^2+y^2},z)$.


An electromagnetic gauge transformation multiplies
the pairing matrix on bond $ij$ by
$e^{ie(\chi_i+\chi_j)/\hbar}$.
We prescribe the phase at the bond midpoint,
$\theta_{ij}=\theta[(\mathbf r_i+
\mathbf r_j)/2]$, which agrees with the endpoint
average to leading order for a smooth local phase.
For the uniform pairing block $D_{ij}$
we use
\begin{align}
D_{ij}^{\rm TRSB}
&=
e^{i\theta_{ij}}D_{ij},
\nonumber\\
D_{ij}^{\rm TRS}
&=
U_{ij}D_{ij}U_{ij}^T,
\quad
U_{ij}=e^{i\theta_{ij}\sigma_z/2}.
\label{SM:pairing}
\end{align}
For a TRS ring, $\theta$ specifies a spin rotation.
The equal-spin components acquire opposite phases
and the opposite-spin component on the $z$ bond
is unchanged.
The filament field is auxiliary in this construction
and no magnetic flux is imposed on the TRS ring.
Bonds crossing the periodic boundaries retain their
uniform values.


\section{Bound states of TRS vortex rings}
\label{SM_TRS}

In this appendix, we present an analytical explanation
of the half-integer-quantized bound-state spectrum
of a single time-reversal-symmetric (TRS) vortex ring
and the emergence of Majorana zero modes (MZMs)
on two Hopf-linked TRS vortex rings.
We first derive the low-energy effective Hamiltonian
of a straight TRS vortex line and subsequently
consider the boundary conditions of the Majorana
modes propagating along a closed vortex ring.

\subsection{Majorana zero modes on a straight
TRS vortex line}

We consider the three-dimensional $p$-wave
superconductor described by the Bogoliubov--de
Gennes (BdG) Hamiltonian
\begin{equation}
\begin{aligned}
    H_0(\mathbf{k})
    ={}&\xi_{\mathbf{k}}\tau_z
    +\Delta\sin k_x\tau_x\sigma_z\\
    &-\Delta\sin k_y\tau_y
    -\Delta\sin k_z\tau_x\sigma_x,
\end{aligned}
\label{SM_H0}
\end{equation}
where
\begin{equation}
    \xi_{\mathbf{k}}
    =\frac{1}{m}\sum_{j=x,y,z}(1-\cos k_j)-\mu.
\end{equation}
Here $\tau_j$ and $\sigma_j$ are Pauli matrices
acting on the particle-hole and spin degrees of
freedom, respectively. The Nambu basis is chosen as
\begin{equation}
    \Psi_{\mathbf{k}}=
    (c_{\mathbf{k}\uparrow},
    c_{\mathbf{k}\downarrow},
    c^{\dagger}_{-\mathbf{k}\uparrow},
    c^{\dagger}_{-\mathbf{k}\downarrow})^T.
\end{equation}
The particle-hole and time-reversal operators
are given by
\begin{equation}
    \mathcal{C}=\tau_x K,\qquad
    \mathcal{T}=i\sigma_y K,
\end{equation}
where $K$ denotes complex conjugation.
They satisfy
$\mathcal{C}^{2}=1$ and $\mathcal{T}^{2}=-1$.

We first introduce a straight TRS vortex line
along the $z$ direction. The translational
symmetry along the vortex line is preserved,
such that $k_z$ remains a good quantum number.
In cylindrical coordinates $(r,\alpha,z)$,
the pairing matrix is transformed according to
\begin{equation}
    D_j\rightarrow U(\alpha)D_jU^T(\alpha),
    \qquad
    U(\alpha)=e^{iw\alpha\sigma_z/2},
    \label{SM_spinrotation}
\end{equation}
where $w=\pm1$ denotes the winding number of
a singly quantized vortex.

The pairing matrices along the three directions
are consequently given by
\begin{equation}
\begin{aligned}
    D_x(\alpha)
    &=\frac{\Delta}{2i}
    \begin{pmatrix}
    e^{iw\alpha}&0\\
    0&-e^{-iw\alpha}
    \end{pmatrix},\\
    D_y(\alpha)
    &=\frac{\Delta}{2}
    \begin{pmatrix}
    e^{iw\alpha}&0\\
    0&e^{-iw\alpha}
    \end{pmatrix},\\
    D_z(\alpha)
    &=-\frac{\Delta}{2i}
    \begin{pmatrix}
    0&1\\
    1&0
    \end{pmatrix}.
\end{aligned}
\label{SM_pairing}
\end{equation}
The two equal-spin pairing components acquire
opposite phase windings, whereas the
opposite-spin pairing component remains unchanged.

At $k_z=0$, the opposite-spin pairing vanishes.
The BdG Hamiltonian can thus be decomposed into
two independent spin sectors,
\begin{equation}
    H_{\perp}=
    \begin{pmatrix}
    h_{\uparrow}&0\\
    0&h_{\downarrow}
    \end{pmatrix},
    \label{SM_spinblocks}
\end{equation}
after rearranging the Nambu basis as
$(c_{\uparrow},c_{\uparrow}^{\dagger},
c_{\downarrow},c_{\downarrow}^{\dagger})^T$.

In the absence of the vortex, the two blocks
are written as
\begin{equation}
\begin{aligned}
    h_{\uparrow}(\mathbf{k}_{\perp})
    &=
    \xi_{\perp}\tau_z
    +\Delta\sin k_x\tau_x
    -\Delta\sin k_y\tau_y,\\
    h_{\downarrow}(\mathbf{k}_{\perp})
    &=
    \xi_{\perp}\tau_z
    -\Delta\sin k_x\tau_x
    -\Delta\sin k_y\tau_y,
\end{aligned}
\label{SM_chiralblocks}
\end{equation}
where
\begin{equation}
    \xi_{\perp}
    =\frac{2-\cos k_x-\cos k_y}{m}-\mu.
\end{equation}
These two blocks describe two chiral $p$-wave
superconductors with opposite chiralities.
For $0<\mu<2/m$, their Chern numbers satisfy
\begin{equation}
    \mathcal{N}_{\uparrow}
    =-\mathcal{N}_{\downarrow},
    \qquad
    |\mathcal{N}_{\uparrow}|=1.
\end{equation}
The Chern numbers follow from the opposite
orientations of the two pairing textures and
the band inversion at $\mathbf{k}_{\perp}=0$.
A singly quantized vortex in each spin sector
therefore binds an odd number of MZMs.
In the absence of additional accidental zero
modes, there is one MZM in each sector.

To explicitly obtain the zero-energy wave
functions, we consider the continuum limit
of Eq.~(\ref{SM_chiralblocks}).
For the spin-up sector, the real-space BdG
Hamiltonian takes the form
\begin{equation}
    h_{\uparrow}=
    \begin{pmatrix}
    -\dfrac{\nabla_{\perp}^{2}}{2m}-\mu
    &\hat{\Delta}_{\uparrow}\\
    \hat{\Delta}_{\uparrow}^{\dagger}
    &\dfrac{\nabla_{\perp}^{2}}{2m}+\mu
    \end{pmatrix},
    \label{SM_hup}
\end{equation}
where
\begin{equation}
    \hat{\Delta}_{\uparrow}
    =\frac{\Delta}{2}
    \left\{
    F(r)e^{iw\alpha},p_x+ip_y
    \right\}.
    \label{SM_Dup}
\end{equation}
Here $\{A,B\}=AB+BA$ denotes the
anticommutator, and $F(r)$ describes the
radial profile of the pairing amplitude,
with $F(r)\rightarrow1$ as $r\rightarrow\infty$.
The symmetrization in Eq.~(\ref{SM_Dup})
accounts for the spatial dependence of the
$p$-wave pairing.

Using
\begin{equation}
    p_x+ip_y
    =-ie^{i\alpha}
    \left(
    \partial_r+\frac{i}{r}\partial_{\alpha}
    \right),
\end{equation}
we obtain
\begin{equation}
\begin{aligned}
    \hat{\Delta}_{\uparrow}
    ={}&-i\Delta e^{i(w+1)\alpha}
    \bigg[
    F(r)\left(
    \partial_r+\frac{i}{r}\partial_{\alpha}
    \right)\\
    &+\frac{F'(r)}{2}
    -\frac{wF(r)}{2r}
    \bigg].
\end{aligned}
\label{SM_Dpolar}
\end{equation}
The zero-energy eigenstate satisfies
\begin{equation}
    h_{\uparrow}
    \begin{pmatrix}
    u_{\uparrow}\\
    v_{\uparrow}
    \end{pmatrix}
    =0.
\end{equation}
Owing to particle-hole symmetry, the Majorana
condition can be imposed as
\begin{equation}
    v_{\uparrow}(\mathbf{r})
    =u_{\uparrow}^{*}(\mathbf{r}).
\end{equation}
We take the following ansatz,
\begin{equation}
\begin{aligned}
    u_{\uparrow}(r,\alpha)
    &=e^{i\pi/4}e^{il\alpha}f(r),\\
    v_{\uparrow}(r,\alpha)
    &=e^{-i\pi/4}e^{-il\alpha}f(r),
\end{aligned}
\label{SM_ansatz}
\end{equation}
where $f(r)$ is a real function.
Matching the angular dependence of the kinetic
and pairing terms gives
\begin{equation}
    l=w+1-l,
\end{equation}
and hence
\begin{equation}
    l=\frac{w+1}{2}.
    \label{SM_l}
\end{equation}
For $w=\pm1$, $l$ is an integer, and the
wave function is single valued.

Substituting Eq.~(\ref{SM_ansatz}) into the
zero-energy BdG equation yields
\begin{equation}
\begin{aligned}
    &-\frac{1}{2m}
    \left(
    f''+\frac{1}{r}f'
    -\frac{l^2}{r^2}f
    \right)-\mu f\\
    &\quad-\Delta
    \left[
    Ff'+\frac{1}{2}
    \left(F'+\frac{F}{r}\right)f
    \right]=0.
\end{aligned}
\label{SM_radial}
\end{equation}
Introducing
\begin{equation}
    f(r)=
    \exp\left[
    -m\Delta\int_0^r F(r')dr'
    \right]g(r),
\end{equation}
we obtain
\begin{equation}
\begin{aligned}
    g''+\frac{1}{r}g'
    +\left[
    2m\mu-m^2\Delta^2F^2(r)
    -\frac{l^2}{r^2}
    \right]g=0.
\end{aligned}
\label{SM_g}
\end{equation}
For simplicity, we consider the constant-amplitude
approximation $F(r)=1$ outside an infinitesimally
small vortex core. For $2m\mu>m^2\Delta^2$,
Eq.~(\ref{SM_g}) reduces to the Bessel equation.
The regular solution is
\begin{equation}
    f(r)=\mathcal{A}
    e^{-m\Delta r}
    J_{|l|}\left(
    \sqrt{2m\mu-m^2\Delta^2}\,r
    \right),
    \label{SM_wavefunction}
\end{equation}
where $\mathcal{A}$ is a normalization constant
and $J_{|l|}$ is the Bessel function of the
first kind. The exponential factor describes
the localization of the MZM in the vortex core,
with a characteristic localization length
$\xi_{\rm M}=1/(m\Delta)$ in this continuum
approximation.

Returning to the original four-component Nambu
basis, the two normalized zero-energy states
can be written as
\begin{equation}
    \Phi_1=
    \begin{pmatrix}
    u_{\uparrow}\\
    0\\
    u_{\uparrow}^{*}\\
    0
    \end{pmatrix},
    \qquad
    \Phi_2=
    \begin{pmatrix}
    0\\
    -u_{\uparrow}^{*}\\
    0\\
    -u_{\uparrow}
    \end{pmatrix}.
    \label{SM_Phi}
\end{equation}
They satisfy
\begin{equation}
\begin{aligned}
    \mathcal{C}\Phi_1&=\Phi_1,\qquad
    \mathcal{C}\Phi_2=\Phi_2,\\
    \mathcal{T}\Phi_1&=\Phi_2,\qquad
    \mathcal{T}\Phi_2=-\Phi_1.
\end{aligned}
\label{SM_CT}
\end{equation}
Therefore, the two MZMs constitute a
Majorana Kramers pair (MKP).

\subsection{Dispersive Majorana modes along
the vortex line}

We next consider a finite momentum $k_z$ along
the vortex line. The BdG Hamiltonian can be
decomposed as
\begin{equation}
    H(k_z)=H_{\perp}+H_z(k_z),
\end{equation}
where
\begin{equation}
    H_z(k_z)=
    \frac{1-\cos k_z}{m}\tau_z
    -\Delta\sin k_z\tau_x\sigma_x.
    \label{SM_Hz}
\end{equation}
Expanding Eq.~(\ref{SM_Hz}) around $k_z=0$
gives
\begin{equation}
    H_z(k_z)=
    -\Delta k_z\tau_x\sigma_x
    +\frac{k_z^2}{2m}\tau_z
    +O(k_z^3).
    \label{SM_Hzexpand}
\end{equation}
Treating $H_z(k_z)$ as a perturbation, we
project the BdG Hamiltonian onto the two
zero-energy states $\Phi_1$ and $\Phi_2$.
The matrix elements of the effective
Hamiltonian are
\begin{equation}
    [H_{\rm eff}(k_z)]_{ij}
    =\langle\Phi_i|H_z(k_z)|\Phi_j\rangle,
    \quad i,j=1,2.
    \label{SM_projection}
\end{equation}
Using Eq.~(\ref{SM_Phi}), we readily obtain
\begin{equation}
\begin{aligned}
    \tau_x\sigma_x\Phi_1&=-\Phi_2,\\
    \tau_x\sigma_x\Phi_2&=-\Phi_1.
\end{aligned}
\label{SM_action}
\end{equation}
Consequently,
\begin{equation}
\begin{aligned}
    \langle\Phi_1|\tau_x\sigma_x|\Phi_1\rangle
    &=0,\\
    \langle\Phi_2|\tau_x\sigma_x|\Phi_2\rangle
    &=0,\\
    \langle\Phi_1|\tau_x\sigma_x|\Phi_2\rangle
    &=-1.
\end{aligned}
\end{equation}
Moreover, the Majorana condition and the
orthogonality of the two spin sectors imply
\begin{equation}
    \langle\Phi_i|\tau_z|\Phi_j\rangle=0.
\end{equation}
To first order in $k_z$, the effective
Hamiltonian is therefore given by
\begin{equation}
    H_{\rm eff}(k_z)
    =\Delta k_z
    \begin{pmatrix}
    0&1\\
    1&0
    \end{pmatrix}
    =\Delta k_z\eta_x,
    \label{SM_Heff}
\end{equation}
where $\eta_j$ are Pauli matrices acting on
the two-dimensional Majorana subspace.

Diagonalizing Eq.~(\ref{SM_Heff}) yields
\begin{equation}
    E_{\pm}(k_z)=\pm\Delta k_z+O(k_z^2),
    \label{SM_dispersion}
\end{equation}
with the corresponding eigenstates
\begin{equation}
    \Phi_{\pm}
    =\frac{1}{\sqrt{2}}(\Phi_1\pm\Phi_2).
\end{equation}
The two branches propagate in opposite
directions along the vortex line and are
related by time-reversal symmetry.
Thus, a straight TRS vortex line supports
a pair of helical Majorana modes.

The above projection also applies directly
to the lattice Hamiltonian for a straight
vortex line along the $z$ direction, since
the relations in Eq.~(\ref{SM_action}) follow
from the spin structure and the Majorana
condition, independently of the detailed
radial dependence of the wave functions.

\subsection{Half-integer-quantized spectrum
of a single TRS vortex ring}
\begin{figure*}[t]
\centering
\includegraphics[width=\textwidth]{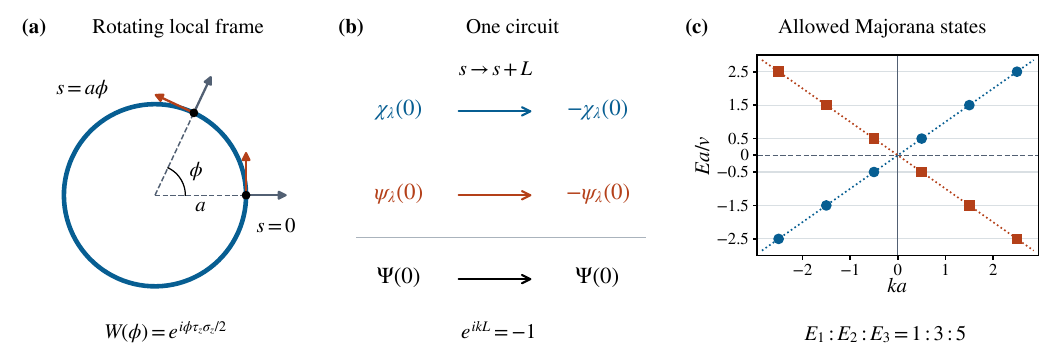}
\caption{
Origin of the half-integer-quantized spectrum
of a single TRS vortex ring.
(a) Rotation of the local coordinate frame
along a circular vortex ring of radius $a$.
The red and gray arrows denote the local
tangential and radial directions, respectively.
(b) Upon traversing the vortex ring once,
the local Majorana basis $\chi_\lambda$
acquires a minus sign owing to the $2\pi$
rotation of the spinor.
The single-valuedness of the full BdG wave
function $\Psi$ therefore imposes an
antiperiodic boundary condition on the
envelope function $\psi_\lambda$.
(c) Half-integer quantization of the two
counterpropagating Majorana branches.
The blue circles and red squares indicate
the allowed states on the two branches
$E_\pm=\pm vk$, respectively.
The positive-energy levels form Kramers
doublets with $E_1:E_2:E_3=1:3:5$
in the linear-dispersion approximation.
}
\label{fig:half_integer}
\end{figure*}
We now consider a circular TRS vortex ring
of radius $a$ lying in the $xy$ plane,
as illustrated in Fig.~\ref{geometry}(a).
The position of the vortex core is
parametrized by 
\begin{equation}
    \mathbf{R}(\phi)
    =a(\cos\phi,\sin\phi,0),
\end{equation}
where $0\leq\phi<2\pi$.
The arc length along the vortex ring is
$s=a\phi$, and the circumference is
$L=2\pi a$.

For a vortex ring with a radius much larger
than the localization length of the vortex
bound states, the low-energy modes can be
described locally by the helical Majorana
modes of a straight vortex line.

In the local basis of counterpropagating
Majorana modes, the effective Hamiltonian
takes the form
\begin{equation}
    H_{\rm ring}=-iv\eta_z\partial_s,
    \label{SM_Hring}
\end{equation}
where $v$ denotes the effective velocity along
the vortex ring. We first assume a uniform
velocity and neglect higher-order corrections
arising from the curvature and lattice
anisotropy.

The boundary condition of the Majorana modes
is determined by the rotation of their local
basis upon traversing the vortex ring.
To illustrate this point, we consider the
continuum Hamiltonian
\begin{equation}
\begin{aligned}
    H_0(\mathbf{k})
    ={}&\left(\frac{\mathbf{k}^2}{2m}
    -\mu\right)\tau_z\\
    &+\Delta(k_x\tau_x\sigma_z
    -k_y\tau_y-k_z\tau_x\sigma_x).
\end{aligned}
\label{SM_continuum}
\end{equation}
As shown in Fig.~\ref{fig:half_integer}(a), under a spatial rotation about the $z$ axis
by an angle $\phi$, the momentum transforms as 
\begin{equation}
\begin{aligned}
    k_x'&=k_x\cos\phi-k_y\sin\phi,\\
    k_y'&=k_x\sin\phi+k_y\cos\phi.
\end{aligned}
\end{equation}
The corresponding rotation in the Nambu
space is represented by
\begin{equation}
    W(\phi)=e^{i\phi\tau_z\sigma_z/2}.
    \label{SM_W}
\end{equation}
One can verify that
\begin{equation}
\begin{aligned}
    W(\phi)\tau_x\sigma_zW^{\dagger}(\phi)
    &=\tau_x\sigma_z\cos\phi
    -\tau_y\sin\phi,\\
    W(\phi)\tau_yW^{\dagger}(\phi)
    &=\tau_y\cos\phi
    +\tau_x\sigma_z\sin\phi,\\
    W(\phi)\tau_x\sigma_xW^{\dagger}(\phi)
    &=\tau_x\sigma_x.
\end{aligned}
\end{equation}
Therefore,
\begin{equation}
    W(\phi)H_0(\mathbf{k})W^{\dagger}(\phi)
    =H_0(R_z(\phi)\mathbf{k}),
    \label{SM_rotation}
\end{equation}
where $R_z(\phi)$ denotes the spatial
rotation about the $z$ axis.

For the circular vortex ring, the vortex
phase depends only on $\rho$ and $z$ and
is independent of $\phi$.
The local transverse Hamiltonians at
different positions along the ring are thus
related by the above rotation in the
rotationally invariant continuum limit.

Let $\chi_{\lambda}(\mathbf{r}_{\perp};\phi)$
denote a local transverse Majorana wave function,
where $\lambda=\pm$ labels the two propagating
branches and $\mathbf{r}_{\perp}$ denotes the
local transverse coordinates.
In the corotating frame, we may choose
\begin{equation}
    \chi_{\lambda}(\mathbf{r}_{\perp};\phi)
    =W(\phi)
    \chi_{\lambda}(\mathbf{r}_{\perp};0).
    \label{SM_localbasis}
\end{equation}
Upon traversing the vortex ring once, we have
\begin{equation}
    W(2\pi)=e^{i\pi\tau_z\sigma_z}
    =-\mathbb{I}_4.
\end{equation}
Consequently,
\begin{equation}
    \chi_{\lambda}(\mathbf{r}_{\perp};2\pi)
    =-\chi_{\lambda}(\mathbf{r}_{\perp};0).
    \label{SM_minus}
\end{equation}
This minus sign originates from the spinor
nature of the BdG wave functions under
a $2\pi$ rotation.

The full wave function of a low-energy
vortex-ring bound state can be expanded as
\begin{equation}
    \Psi(\mathbf{r})
    =\sum_{\lambda=\pm}
    \psi_{\lambda}(s)
    \chi_{\lambda}(\mathbf{r}_{\perp};\phi),
    \label{SM_fullwave}
\end{equation}
where $\psi_{\lambda}(s)$ is the
one-dimensional envelope function.
The single-valuedness of $\Psi(\mathbf{r})$,
together with Eq.~(\ref{SM_minus}), requires
\begin{equation}
    \psi_{\lambda}(s+L)
    =-\psi_{\lambda}(s).
    \label{SM_APBC}
\end{equation}
The Majorana modes therefore obey an
antiperiodic boundary condition [Fig.~\ref{fig:half_integer}(b)].

Taking
\begin{equation}
    \psi_{\lambda}(s)
    =\frac{1}{\sqrt{L}}e^{iks},
\end{equation}
we obtain
\begin{equation}
    e^{ikL}=-1,
\end{equation}
which gives the allowed momenta
\begin{equation}
    k_n=\frac{2\pi}{L}
    \left(n+\frac{1}{2}\right),
    \qquad n\in\mathbb{Z}.
    \label{SM_halfk}
\end{equation}
Substituting Eq.~(\ref{SM_halfk}) into
Eq.~(\ref{SM_Hring}), we obtain
\begin{equation}
    E_{n,\pm}
    =\pm\frac{2\pi v}{L}
    \left(n+\frac{1}{2}\right)
    =\pm\frac{v}{a}
    \left(n+\frac{1}{2}\right).
    \label{SM_halfspectrum}
\end{equation}
The positive-energy levels are thus given by
\begin{equation}
    E_1=\frac{v}{2a},\qquad
    E_2=\frac{3v}{2a},\qquad
    E_3=\frac{5v}{2a},\quad\cdots.
\end{equation}
Each level is doubly degenerate since
\begin{equation}
    E_{n,+}=E_{-n-1,-},
\end{equation}
and the two corresponding states form a
Kramers pair.
As shown in Fig.~\ref{fig:half_integer}(c), the low-energy spectrum consequently satisfies
\begin{equation}
    E_1:E_2:E_3:\cdots=1:3:5:\cdots,
    \label{SM_ratio}
\end{equation}
in agreement with the numerical results in
Fig.~\ref{spin}(a).
The absence of the zero-momentum state
accounts for the finite excitation gap of
a single TRS vortex ring.

\subsection{Majorana zero modes on Hopf-linked
TRS vortex rings}

We next consider two TRS vortex rings
$C_1$ and $C_2$, as illustrated in
Fig.~\ref{geometry}(c).
The total vortex phase is given by
\begin{equation}
    \theta(\mathbf{r})
    =\theta_1(\mathbf{r})
    +\theta_2(\mathbf{r}),
    \label{SM_totalphase}
\end{equation}
where $\theta_j(\mathbf{r})$ is the phase
generated by the vortex ring $C_j$.

We first consider the Majorana modes
propagating along $C_1$.
The phase winding generated by $C_2$ along
a closed path following $C_1$ satisfies
\begin{equation}
    \oint_{C_1}
    \nabla\theta_2(\mathbf{r})
    \cdot d\mathbf{r}
    =2\pi\ell,
    \label{SM_linkphase}
\end{equation}
where $\ell=\mathrm{Lk}(C_1,C_2)$ denotes
the oriented linking number of the two
vortex rings. Equivalently,
\begin{equation}
    \theta_2(s+L)-\theta_2(s)=2\pi\ell.
    \label{SM_theta2}
\end{equation}
To determine the effect of this additional
phase winding on the Majorana modes, we
introduce the Nambu-space representation of
the spin rotation,
\begin{equation}
    \mathcal{U}(\theta_2)
    =
    \begin{pmatrix}
    U(\theta_2)&0\\
    0&U^{*}(\theta_2)
    \end{pmatrix}
    =e^{i\theta_2\tau_z\sigma_z/2},
    \label{SM_NambuU}
\end{equation}
where $U(\theta_2)=e^{i\theta_2\sigma_z/2}$.
The upper-right pairing block then transforms
as
\begin{equation}
    D_j\rightarrow
    U(\theta_2)D_jU^T(\theta_2),
\end{equation}
in agreement with the microscopic construction
of TRS vortex rings in the main text.

When the distance between the vortex cores
is large compared with the localization
length of the Majorana modes, the phase
generated by $C_2$ varies slowly over the
transverse extent of the bound states on
$C_1$. To leading order in the phase gradient,
the local Majorana basis acquires the
additional transformation
\begin{equation}
    \widetilde{\chi}_{\lambda}(s)
    =\mathcal{U}[\theta_2(s)]
    \chi_{\lambda}(s).
    \label{SM_tildechi}
\end{equation}
Using Eq.~(\ref{SM_theta2}), we obtain
\begin{equation}
\begin{aligned}
    \mathcal{U}[\theta_2(s+L)]
    &=
    e^{i\pi\ell\tau_z\sigma_z}
    \mathcal{U}[\theta_2(s)]\\
    &=(-1)^{\ell}
    \mathcal{U}[\theta_2(s)].
\end{aligned}
\label{SM_additionalminus}
\end{equation}
Therefore, the phase winding of the second
vortex ring contributes an additional factor
$(-1)^{\ell}$ to the Majorana wave functions.

Combining Eq.~(\ref{SM_additionalminus})
with the minus sign arising from the
$2\pi$ rotation of the local frame, we find
\begin{equation}
    \widetilde{\chi}_{\lambda}(s+L)
    =(-1)^{1+\ell}
    \widetilde{\chi}_{\lambda}(s).
\end{equation}
The single-valuedness of the full BdG wave
function consequently requires
\begin{equation}
    \psi_{\lambda}(s+L)
    =(-1)^{1+\ell}\psi_{\lambda}(s).
    \label{SM_generalBC}
\end{equation}
For an untwisted planar vortex ring, the
geometrical minus sign is unchanged under
a smooth deformation of the ring orientation,
provided that the single helical Majorana
channel remains well defined.
The same boundary-condition argument therefore
applies to the second vortex ring.

The allowed momenta are given by
\begin{equation}
    k_n=\frac{2\pi}{L}
    \left(n+\frac{1-\ell}{2}\right),
    \qquad n\in\mathbb{Z},
    \label{SM_generalk}
\end{equation}
where integer shifts of $n$ are immaterial.
The corresponding low-energy spectrum is
\begin{equation}
    E_{n,\pm}
    =\pm\frac{2\pi v}{L}
    \left(n+\frac{1-\ell}{2}\right).
    \label{SM_generalspectrum}
\end{equation}
For two unlinked vortex rings ($\ell=0$),
the Majorana modes obey antiperiodic boundary
conditions, and the bound-state spectrum
remains half-integer quantized.
For two Hopf-linked vortex rings ($|\ell|=1$),
the additional phase of $\pi$ compensates
the geometrical phase of $\pi$, yielding
periodic boundary conditions,
\begin{equation}
    \psi_{\lambda}(s+L)=\psi_{\lambda}(s).
    \label{SM_PBC}
\end{equation}
The corresponding spectrum becomes
\begin{equation}
    E_{n,\pm}=\pm\frac{2\pi v}{L}n,
    \qquad n\in\mathbb{Z}.
    \label{SM_integer}
\end{equation}
In particular, the $n=0$ states satisfy
\begin{equation}
    E_{0,+}=E_{0,-}=0.
\end{equation}
There are thus two MZMs on each vortex ring
and four MZMs in total in the limit of
negligible hybridization between the rings,
consistent with Fig.~\ref{spin}(c).

The corresponding zero-energy envelope
functions are spatially uniform along the
ring in the uniform-velocity approximation.
Together with the exponential localization
in the transverse directions, this accounts
for the ring-shaped probability density
in Fig.~\ref{spin}(d).

More generally, Eq.~(\ref{SM_generalBC})
indicates that the boundary condition depends
only on the parity of the linking number.
An odd linking number allows zero-momentum
Majorana modes, whereas an even linking number
gives rise to half-integer momentum
quantization.

\subsection{Time-reversal symmetry protection
of Majorana Kramers pairs}

The periodic boundary condition on Hopf-linked
vortex rings allows zero-momentum states in
the helical Majorana spectrum.
We now investigate their stability against
perturbations.

In the basis of two Majorana modes, the
particle-hole and time-reversal operators
can be represented as
\begin{equation}
    \mathcal{C}_{\rm eff}=K,\qquad
    \mathcal{T}_{\rm eff}=i\eta_yK,
    \label{SM_effectivesymmetries}
\end{equation}
up to an overall phase convention.
The corresponding low-energy Hamiltonian is
\begin{equation}
    H_{\rm eff}(k)=vk\eta_z.
\end{equation}
It satisfies
\begin{equation}
\begin{aligned}
    \mathcal{C}_{\rm eff}H_{\rm eff}(k)
    \mathcal{C}_{\rm eff}^{-1}
    &=-H_{\rm eff}(-k),\\
    \mathcal{T}_{\rm eff}H_{\rm eff}(k)
    \mathcal{T}_{\rm eff}^{-1}
    &=H_{\rm eff}(-k).
\end{aligned}
\end{equation}
At $k=0$, a general Hermitian perturbation
in the two-dimensional Majorana subspace
can be written as
\begin{equation}
    \delta H=d_0\eta_0+d_x\eta_x
    +d_y\eta_y+d_z\eta_z,
\end{equation}
where $d_j$ are real coefficients.
Particle-hole symmetry requires
\begin{equation}
    \delta H^{*}=-\delta H,
\end{equation}
which gives
\begin{equation}
    d_0=d_x=d_z=0.
\end{equation}
The only remaining perturbation is therefore
\begin{equation}
    \delta H=M\eta_y.
    \label{SM_mass}
\end{equation}
Since $\{\eta_y,\eta_z\}=0$, this term
opens a gap in the helical Majorana spectrum,
\begin{equation}
    E_{\pm}(k)=\pm\sqrt{v^2k^2+M^2}.
    \label{SM_massdispersion}
\end{equation}
In particular, the two zero-momentum states
are shifted to energies $\pm|M|$.
Particle-hole symmetry alone is therefore
insufficient to protect the two MZMs.

Under time reversal, the mass term transforms
as
\begin{equation}
    \mathcal{T}_{\rm eff}
    (M\eta_y)
    \mathcal{T}_{\rm eff}^{-1}
    =-M\eta_y.
\end{equation}
Consequently, time-reversal symmetry requires
$M=0$ and forbids the opening of a gap
at $k=0$.

The same conclusion can be obtained directly
in terms of the Majorana operators.
Let $\gamma_{j1}$ and $\gamma_{j2}$ denote
the two MZMs on the $j$th vortex ring,
satisfying
\begin{equation}
    \gamma_{j\alpha}^{\dagger}
    =\gamma_{j\alpha},
    \qquad
    \{\gamma_{j\alpha},\gamma_{j'\beta}\}
    =2\delta_{jj'}\delta_{\alpha\beta}.
\end{equation}
The two Majorana operators are related by
time reversal according to
\begin{equation}
\begin{aligned}
    \mathcal{T}\gamma_{j1}\mathcal{T}^{-1}
    &=\gamma_{j2},\\
    \mathcal{T}\gamma_{j2}\mathcal{T}^{-1}
    &=-\gamma_{j1}.
\end{aligned}
\label{SM_MKPtransformation}
\end{equation}
The most general quadratic hybridization
term between the two MZMs on the same
vortex ring is
\begin{equation}
    H_{\rm intra}
    =\frac{i}{2}\epsilon_j
    \gamma_{j1}\gamma_{j2}.
\end{equation}
Using the antiunitarity of $\mathcal{T}$,
we find
\begin{equation}
\begin{aligned}
    &\mathcal{T}
    (i\gamma_{j1}\gamma_{j2})
    \mathcal{T}^{-1}\\
    &\quad=(-i)\gamma_{j2}(-\gamma_{j1})\\
    &\quad=-i\gamma_{j1}\gamma_{j2}.
\end{aligned}
\end{equation}
Time-reversal symmetry thus requires
$\epsilon_j=0$.
The two MZMs on each vortex ring constitute
a symmetry-protected MKP.

However, time-reversal symmetry allows
hybridization between the MZMs localized
on different vortex rings.
For example, the coupling
\begin{equation}
    H_{\rm inter}
    =\frac{it}{2}
    (\gamma_{11}\gamma_{21}
    -\gamma_{12}\gamma_{22})
    \label{SM_inter}
\end{equation}
satisfies
\begin{equation}
    \mathcal{T}H_{\rm inter}
    \mathcal{T}^{-1}=H_{\rm inter}.
\end{equation}
Such a coupling splits the four MZMs into
two Kramers-degenerate levels at opposite
energies. The coupling strength decreases
with the spatial overlap of the Majorana
wave functions and becomes exponentially
small for well-separated vortex cores in
a fully gapped bulk.

The small energy splitting of the four
near-zero-energy states in Fig.~\ref{spin}(c)
can therefore be attributed to the finite
overlap between the two vortex rings.
In the limit of vanishing interring
hybridization, an MKP remains at zero
energy on each vortex ring.


\section{Bound states and symmetry protection
of TRSB vortex rings}
\label{SM_TRSB}

In this appendix, we investigate the origin of
the half-integer-quantized spectrum and the
double degeneracy of a single TRSB vortex ring.
We further demonstrate the chiral symmetry
protection of the MZMs on two Hopf-linked
TRSB vortex rings and discuss the corresponding
chiral indices.

\subsection{Low-energy bound states and
momentum quantization}

For a TRSB vortex, all pairing components
acquire the same superconducting phase,
\begin{equation}
    D_j(\mathbf r)
    =e^{i\theta(\mathbf r)}D_j,
    \qquad j=x,y,z,
    \label{SM_TRSBpair}
\end{equation}
where
\begin{equation}
    (D_x,D_y,D_z)
    =\frac{\Delta}{2i}
    (\sigma_z,i\sigma_0,-\sigma_x).
\end{equation}
We first consider a straight TRSB vortex line
along the $z$ direction. At $k_z=0$, the
opposite-spin pairing vanishes, and the BdG
Hamiltonian decouples into two spin sectors.
In the continuum limit, the corresponding
pairing operators are
\begin{equation}
\begin{aligned}
    \hat{\Delta}_{\uparrow}
    &=\frac{\Delta}{2}
    \{F(r)e^{iw\alpha},p_x+ip_y\},\\
    \hat{\Delta}_{\downarrow}
    &=-\frac{\Delta}{2}
    \{F(r)e^{iw\alpha},p_x-ip_y\}.
\end{aligned}
\label{SM_TRSBblocks}
\end{equation}
Here $w=\pm1$ denotes the vortex winding
number. In contrast to the TRS vortex studied
in Appendix~\ref{SM_TRS}, the two spin sectors
have opposite pairing chiralities and identical
vortex windings. In the topological regime,
each sector supports an MZM at $k_z=0$.

The angular dependence of the two MZMs can
be obtained by repeating the calculation in
Appendix~\ref{SM_TRS}. Taking
$u_\sigma(r,\alpha)\propto
e^{il_\sigma\alpha}f_\sigma(r)$ and imposing
the Majorana condition
$v_\sigma=u_\sigma^*$, we obtain
\begin{equation}
    l_\uparrow=\frac{w+1}{2},\qquad
    l_\downarrow=\frac{w-1}{2}.
    \label{SM_TRSBl}
\end{equation}
For $w=1$, the two angular momentum quantum
numbers are $l_\uparrow=1$ and
$l_\downarrow=0$. The opposite-spin pairing
along the vortex line also carries the vortex
phase. To first order in $k_z$, its upper-right
block is
\begin{equation}
    D_z(k_z)=-\Delta k_z
    F(r)e^{iw\alpha}\sigma_x.
\end{equation}
The angular dependence of its matrix element
between the two Majorana modes contains the
factor
\begin{equation}
    \int_0^{2\pi}d\alpha\,
    e^{i(w-l_\uparrow-l_\downarrow)\alpha}
    =2\pi,
\end{equation}
where we have used
$l_\uparrow+l_\downarrow=w$.
Thus, the longitudinal pairing can couple
the two Majorana modes at finite $k_z$.
The corresponding velocity depends on the
overlap of their radial wave functions.

Let $\Phi_1$ and $\Phi_2$ denote normalized
Majorana wave functions at $k_z=0$. Projecting
the longitudinal Hamiltonian onto this subspace
gives
\begin{equation}
    H_{\rm eff}(k_z)=
    k_z
    \begin{pmatrix}
    0&v_z\\
    v_z&0
    \end{pmatrix}
    +O(k_z^2),
    \label{SM_TRSBline}
\end{equation}
where
\begin{equation}
    v_z=
    \left\langle\Phi_1\left|
    \frac{\partial H}{\partial k_z}
    \right|_{k_z=0}
    \right|\Phi_2\rangle.
\end{equation}
In a self-conjugate Majorana basis, the
coefficient $v_z$ is real by particle-hole
symmetry. The diagonal matrix elements vanish
because the longitudinal pairing couples
opposite spins. For a nonvanishing matrix
element, the resulting low-energy dispersions
are $E_\pm(k_z)\simeq\pm|v_z|k_z$.

We now consider a circular TRSB vortex ring
of radius $a$ in the $xy$ plane. In the
large-radius limit, its low-energy bound
states can be described by propagating
Majorana modes confined to the vortex core.
The phase of the centered vortex ring depends
only on $\rho$ and $z$. Consequently, the
rotation of the local transverse basis is
represented in the continuum model by
\begin{equation}
    W(\phi)=e^{i\phi\tau_z\sigma_z/2}.
\end{equation}
Since $W(2\pi)=-\mathbb I_4$, the local
Majorana basis changes sign upon traversing
the vortex ring. The single-valuedness of the
full BdG wave function therefore requires
\begin{equation}
    \psi(s+L)=-\psi(s),
    \label{SM_TRSBAPBC}
\end{equation}
where $L=2\pi a$. The allowed momenta are
\begin{equation}
    k_n=\frac{2\pi}{L}
    \left(n+\frac12\right),
    \qquad n\in\mathbb Z.
\end{equation}
For the approximately linear counterpropagating
branches, the corresponding low-energy spectrum
is
\begin{equation}
    E_{n,\pm}\simeq
    \pm\frac{2\pi v}{L}
    \left(n+\frac12\right),
    \label{SM_TRSBhalf}
\end{equation}
where $v$ is the effective velocity along the
ring. This result accounts for the approximately
half-integer-quantized spectrum in
Fig.~\ref{charge}(a). The finite curvature of
the vortex ring, lattice anisotropy, and nonlinear
dispersion can modify the level spacings.

For two Hopf-linked TRSB vortex rings, the
phase generated by the second vortex ring
satisfies
\begin{equation}
    \oint_{C_1}\nabla\theta_2\cdot d\mathbf r
    =2\pi\ell,
\end{equation}
where $\ell$ is the linking number. The local
gauge transformation associated with this
phase is
\begin{equation}
    U_c(\theta_2)=
    \begin{pmatrix}
    e^{i\theta_2/2}\sigma_0&0\\
    0&e^{-i\theta_2/2}\sigma_0
    \end{pmatrix}.
\end{equation}
Upon traversing the first vortex ring, this
transformation satisfies
\begin{equation}
    U_c(\theta_2+2\pi\ell)
    =(-1)^\ell U_c(\theta_2).
\end{equation}
Combining the geometrical phase and the phase
generated by linking, we obtain
\begin{equation}
    \psi(s+L)=(-1)^{1+\ell}\psi(s).
\end{equation}
The corresponding momentum quantization
condition is
\begin{equation}
    k_n=\frac{2\pi}{L}
    \left(n+\frac{1-\ell}{2}\right).
    \label{SM_TRSBlink}
\end{equation}
For an odd linking number, the Majorana modes
obey periodic boundary conditions. In the
absence of a mass term, the zero-momentum
states give rise to two MZMs on each vortex
ring. Since the TRSB vortex configuration
breaks time-reversal symmetry, the absence
of the mass term requires a separate symmetry
analysis.

\subsection{Mirror-symmetry-protected double
degeneracy}

We now demonstrate that the double degeneracy
of the single TRSB vortex-ring spectrum is
protected by two anticommuting mirror
symmetries. For convenience, we introduce
the matrices
\begin{equation}
    A_x=\tau_x\sigma_z,\quad
    A_y=-\tau_y,\quad
    A_z=-\tau_x\sigma_x.
\end{equation}
The uniform BdG Hamiltonian can then be
written as
\begin{equation}
    H_0(\mathbf k)=\xi_{\mathbf k}\tau_z
    +\Delta\sum_{j=x,y,z}\sin k_j A_j.
\end{equation}
For a TRSB vortex ring, the pairing matrices
are locally transformed according to
\begin{equation}
    A_j(\theta)=
    e^{i\tau_z\theta/2}
    A_j
    e^{-i\tau_z\theta/2}.
\end{equation}
The pairing phase is evaluated at the midpoint
of each bond in the lattice Hamiltonian.

Let $\mathcal P_x$ and $\mathcal P_y$ denote
the spatial reflections
\begin{equation}
\begin{aligned}
    \mathcal P_x:(x,y,z)&\rightarrow(-x,y,z),\\
    \mathcal P_y:(x,y,z)&\rightarrow(x,-y,z).
\end{aligned}
\end{equation}
Since the centered vortex ring lies in the
$xy$ plane, its pairing phase satisfies
\begin{equation}
    \theta(-x,y,z)=\theta(x,-y,z)
    =\theta(x,y,z)
    \pmod{2\pi}.
\end{equation}
The two mirror operators are defined as
\begin{equation}
    M_x=\sigma_x\mathcal P_x,\qquad
    M_y=\tau_z\sigma_y\mathcal P_y.
    \label{SM_mirrors}
\end{equation}
Their internal parts commute with $\tau_z$
and therefore also commute with the local
gauge transformation
$e^{i\tau_z\theta/2}$.

Using the Pauli-matrix algebra, we obtain
\begin{equation}
\begin{aligned}
    \sigma_x A_x\sigma_x&=-A_x,\\
    \sigma_x A_y\sigma_x&=A_y,\\
    \sigma_x A_z\sigma_x&=A_z.
\end{aligned}
\end{equation}
The sign reversal of $A_x$ compensates the
sign reversal of the $x$-direction momentum
under $\mathcal P_x$. Similarly,
\begin{equation}
\begin{aligned}
    (\tau_z\sigma_y)A_x(\tau_z\sigma_y)&=A_x,\\
    (\tau_z\sigma_y)A_y(\tau_z\sigma_y)&=-A_y,\\
    (\tau_z\sigma_y)A_z(\tau_z\sigma_y)&=A_z.
\end{aligned}
\end{equation}
The sign reversal of $A_y$ compensates the
sign reversal of the $y$-direction momentum
under $\mathcal P_y$. Consequently, the full
vortex-ring Hamiltonian satisfies
\begin{equation}
    M_xHM_x^{-1}=H,\qquad
    M_yHM_y^{-1}=H.
    \label{SM_mirrorcommute}
\end{equation}
Furthermore, since the two spatial reflections
commute with each other, we obtain
\begin{equation}
\begin{aligned}
    M_xM_y
    &=i\tau_z\sigma_z\mathcal P_x\mathcal P_y,\\
    M_yM_x
    &=-i\tau_z\sigma_z\mathcal P_x\mathcal P_y.
\end{aligned}
\end{equation}
It follows that
\begin{equation}
    M_x^2=M_y^2=1,\qquad
    \{M_x,M_y\}=0.
    \label{SM_mirroranti}
\end{equation}
To establish the degeneracy, we choose a
simultaneous eigenstate of $H$ and $M_x$,
\begin{equation}
    H|\psi\rangle=E|\psi\rangle,\qquad
    M_x|\psi\rangle=\lambda_x|\psi\rangle,
\end{equation}
where $\lambda_x=\pm1$. Since $[H,M_y]=0$,
we have
\begin{equation}
    H M_y|\psi\rangle=E M_y|\psi\rangle.
\end{equation}
On the other hand, the anticommutation
relation in Eq.~(\ref{SM_mirroranti}) gives
\begin{equation}
\begin{aligned}
    M_xM_y|\psi\rangle
    &=-M_yM_x|\psi\rangle\\
    &=-\lambda_xM_y|\psi\rangle.
\end{aligned}
\end{equation}
Thus, $|\psi\rangle$ and $M_y|\psi\rangle$
have identical energies and opposite mirror
eigenvalues. Since $M_x$ is Hermitian, these
two states are orthogonal,
\begin{equation}
    \langle\psi|M_y|\psi\rangle=0.
\end{equation}
Every eigenenergy is therefore at least
doubly degenerate. This degeneracy survives
arbitrary perturbations preserving both
mirror symmetries.

For the numerical Hamiltonian of Fig.~\ref{charge}(a),
we find that both mirror commutators vanish
and that the maximum energy difference
within the ten doublets is smaller than
$5\times10^{-16}$. The observed double
degeneracy is therefore a consequence of
the mirror algebra. Upon introducing the
second vortex ring to form a Hopf link,
the pairing phase no longer preserves the
two reflections in Eq.~(\ref{SM_mirrors}).
The exact double degeneracy is consequently
lifted, as observed in Fig.~\ref{charge}(c).

\subsection{Magnetic rotation and chiral symmetry}

We next investigate the residual symmetries
of the Hopf-linked TRSB vortex rings.
The two vortex rings lie in the $xy$ and
$xz$ planes and are centered at $(-b,0,0)$
and $(b,0,0)$, respectively.
Their combined pairing phase is given by
\begin{equation}
\begin{aligned}
    \theta(\mathbf r)
    ={}&f\left(\sqrt{(x+b)^2+y^2},z\right)\\
    &+f\left(\sqrt{(x-b)^2+z^2},-y\right).
\end{aligned}
\label{SM_linkphaseTRSB}
\end{equation}
The phase function of an individual ring
satisfies
\begin{equation}
    e^{if(\rho,-z)}=e^{-if(\rho,z)}.
\end{equation}
Under a twofold spatial rotation about the
$x$ axis,
\begin{equation}
    R_x:(x,y,z)\rightarrow(x,-y,-z),
\end{equation}
both rings are mapped onto themselves, and
the combined phase satisfies
\begin{equation}
    e^{i\theta(R_x\mathbf r)}
    =e^{-i\theta(\mathbf r)}.
    \label{SM_phaseconj}
\end{equation}
In the Nambu basis used in the main text,
the twofold rotation and time-reversal
operators are represented by
\begin{equation}
    C_{2x}=-i\tau_z\sigma_xR_x,\qquad
    \mathcal T=i\sigma_yK.
\end{equation}
Time reversal reverses the vortex winding,
giving
\begin{equation}
    \mathcal T H[\theta]\mathcal T^{-1}
    =H[-\theta].
\end{equation}
The twofold rotation reverses the winding
once again according to
Eq.~(\ref{SM_phaseconj}). Consequently, the
combined magnetic rotation
\begin{equation}
    \mathcal S=C_{2x}\mathcal T
    =i\tau_z\sigma_zR_xK
    \label{SM_magnetic}
\end{equation}
satisfies
\begin{equation}
    \mathcal S H\mathcal S^{-1}=H.
\end{equation}
Since $R_x$ is real and $R_x^2=1$, we obtain
\begin{equation}
\begin{aligned}
    \mathcal S^2
    &=(i\tau_z\sigma_zR_x)
    (i\tau_z\sigma_zR_x)^*\\
    &=+1.
\end{aligned}
\end{equation}
Therefore, the magnetic rotation symmetry
does not give rise to Kramers degeneracy.

The BdG Hamiltonian also possesses the
intrinsic particle-hole symmetry
\begin{equation}
    \mathcal C=\tau_xK,\qquad
    \mathcal C H\mathcal C^{-1}=-H.
\end{equation}
Combining the two antiunitary operators
$\mathcal C$ and $\mathcal S$, we construct
a unitary chiral operator
\begin{equation}
\begin{aligned}
    \Gamma
    &=-\mathcal C\mathcal S\\
    &=\tau_y\sigma_zR_x.
\end{aligned}
\label{SM_Gamma}
\end{equation}
The overall sign of $\Gamma$ is a convention.
The chiral operator satisfies
\begin{equation}
    \Gamma^\dagger=\Gamma,\qquad
    \Gamma^2=1,\qquad
    \{\Gamma,H\}=0.
    \label{SM_chiral}
\end{equation}
In addition, $[\Gamma,\mathcal C]=0$.
For an eigenstate $|\psi_E\rangle$ of energy
$E$, Eq.~(\ref{SM_chiral}) implies
\begin{equation}
    H\Gamma|\psi_E\rangle
    =-E\Gamma|\psi_E\rangle.
\end{equation}
Thus, chiral symmetry relates states at
opposite energies. At zero energy, the
eigenstates can be chosen as simultaneous
eigenstates of $H$ and $\Gamma$, with
chirality $\lambda=\pm1$.

For the Hopf-linked vortex rings considered
in Fig.~\ref{charge}(c), we numerically obtain
\begin{equation}
    \max_{ij}|\{\Gamma,H\}_{ij}|
    <10^{-15},
\end{equation}
confirming the chiral symmetry of the
microscopic lattice Hamiltonian. Since
$\Gamma$ contains a spatial rotation,
its preservation depends on the geometry
of the vortex configuration.

\subsection{Chiralities and spatial distributions of
the Majorana zero modes}

We now determine the chiralities of the four MZMs
on the Hopf-linked TRSB vortex rings.
In a finite system, the Majorana modes on different
vortex rings acquire small energy splittings owing
to their spatial overlap. Individual finite-energy
eigenstates cannot simultaneously be eigenstates
of $H$ and $\Gamma$. We therefore consider the
four-dimensional low-energy subspace
\begin{equation}
\mathcal{L}=\mathrm{span}
\{\Psi_{E_1},\Psi_{E_2},
\Psi_{-E_1},\Psi_{-E_2}\},
\end{equation}
where $E_1$ and $E_2$ denote the two lowest
positive eigenenergies. Since the chiral symmetry
relates eigenstates at opposite energies, this
subspace is invariant under $\Gamma$.
Introducing the matrix
$V=(\Psi_{E_1},\Psi_{E_2},
\Psi_{-E_1},\Psi_{-E_2})$,
we construct the projected chiral operator
\begin{equation}
\Gamma_{\mathcal{L}}=V^\dagger\Gamma V.
\label{SM_projectGamma}
\end{equation}
For the parameters used in Fig.~\ref{charge}(c),
numerical diagonalization gives
\begin{equation}
\mathrm{eig}(\Gamma_{\mathcal{L}})
=\{-1,-1,+1,+1\}.
\label{SM_Gammaeig}
\end{equation}
Let $U$ denote the unitary matrix satisfying
\begin{equation}
U^\dagger\Gamma_{\mathcal{L}}U
=\mathrm{diag}(1,1,-1,-1).
\end{equation}
The corresponding real-space chirality
eigenstates are reconstructed from the four
energy eigenstates as
\begin{equation}
(\psi_{+,1},\psi_{+,2},
\psi_{-,1},\psi_{-,2})=VU,
\end{equation}
where
\begin{equation}
\Gamma|\psi_{\lambda,i}\rangle
=\lambda|\psi_{\lambda,i}\rangle,
\qquad \lambda=\pm1,\quad i=1,2.
\end{equation}
Since $[\Gamma,\mathcal C]=0$ and
$\mathcal C^2=1$, a self-conjugate Majorana
basis can be chosen independently within each
chirality subspace.

Each chirality eigenvalue is doubly degenerate.
To fix the remaining freedom in the choice
of basis and quantify the spatial localization
of the Majorana modes, we define the distances
from a lattice site $\mathbf r$ to the two
vortex cores,
\begin{equation}
\begin{aligned}
d_A(\mathbf r)
&=\sqrt{\left[\sqrt{(x+b)^2+y^2}
-a\right]^2+z^2},\\
d_B(\mathbf r)
&=\sqrt{\left[\sqrt{(x-b)^2+z^2}
-a\right]^2+y^2}.
\end{aligned}
\end{equation}
Here $A$ and $B$ denote the vortex rings
in the $xy$ and $xz$ planes, respectively.
We introduce the spatial region
$\Omega_A=\{\mathbf r:d_A(\mathbf r)
<d_B(\mathbf r)\}$ and diagonalize the
spatial overlap matrix within each chirality
subspace,
\begin{equation}
W_{ij}^{\lambda}
=\sum_{\mathbf r\in\Omega_A}
\psi_{\lambda,i}^{\dagger}(\mathbf r)
\psi_{\lambda,j}(\mathbf r).
\label{weights}
\end{equation}
The eigenvalues of $W^\lambda$ measure the
probability weights of the resulting orthonormal
states in $\Omega_A$. For the parameters
used in Fig.~\ref{charge}(c), we obtain
\begin{equation}
\begin{aligned}
\mathrm{eig}(W^+)
&\simeq\{0.999145,0.999291\},\\
\mathrm{eig}(W^-)
&\simeq\{0.000709,0.000855\}.
\end{aligned}
\label{SM_weightresults}
\end{equation}

To visualize the spatial distributions of the
Majorana modes with different chiralities, we
calculate the summed probability density within
each chirality sector,
\begin{equation}
    P_\lambda(\mathbf r)
    =\sum_{i=1}^{2}\sum_{\alpha=1}^{4}
    |\psi_{\lambda,i,\alpha}(\mathbf r)|^2,
    \qquad \lambda=\pm1,
    \label{SM_chiraldensity}
\end{equation}
where $\alpha$ labels the four internal degrees
of freedom in Nambu and spin space.
Although the individual chirality eigenstates
are not uniquely determined owing to the
twofold degeneracy of each chirality eigenvalue,
the summed probability density
$P_\lambda(\mathbf r)$ is invariant under
arbitrary unitary transformations within the
corresponding chirality subspace.
As shown in Fig.~\ref{fig:chirality}(a),
the probability density $P_+(\mathbf r)$
exhibits a ring-shaped distribution in the
$xy$ view and a narrow strip in the $xz$
view, indicating that the two positive-chirality
MZMs are localized on the vortex ring in the
$xy$ plane.
Conversely, $P_-(\mathbf r)$ exhibits a narrow
strip in the $xy$ view and a ring-shaped
distribution in the $xz$ view
[Fig.~\ref{fig:chirality}(b)], indicating that
the two negative-chirality MZMs are localized
on the vortex ring in the $xz$ plane.
Consistent with Eq.~(\ref{SM_weightresults}),
approximately $99.92\%$ of the total probability
weight of each chirality sector is concentrated
in the region closer to its corresponding
vortex ring.
These results demonstrate that the two MZMs
on the same vortex ring possess identical
chirality, whereas those on different vortex
rings possess opposite chiralities.

The identical chirality of the two Majorana
modes on each vortex ring forbids their
hybridization in the presence of chiral
symmetry. To see this, consider a perturbation
$\delta H$ satisfying
$\{\Gamma,\delta H\}=0$.
For two chirality eigenstates
$|\psi_i\rangle$ and $|\psi_j\rangle$,
we have
\begin{equation}
\begin{aligned}
\langle\psi_i|\delta H|\psi_j\rangle
&=-\langle\psi_i|
\Gamma\delta H\Gamma|\psi_j\rangle\\
&=-\lambda_i\lambda_j
\langle\psi_i|\delta H|\psi_j\rangle.
\end{aligned}
\label{SM_selectionrule}
\end{equation}
For $\lambda_i=\lambda_j$, the corresponding
matrix element vanishes identically.
Consequently, chiral symmetry forbids the
hybridization of the two Majorana modes
on the same vortex ring. Hybridization between
Majorana modes on different vortex rings is
allowed because of their opposite chiralities,
but is exponentially suppressed as the
separation between the vortex cores increases.

In the basis
$(\psi_{+,1},\psi_{+,2},
\psi_{-,1},\psi_{-,2})$, the projected
low-energy Hamiltonian takes the
block-off-diagonal form
\begin{equation}
H_{\mathrm{eff}}=
\begin{pmatrix}
0&T\\
T^\dagger&0
\end{pmatrix},
\label{SM_interTRSB}
\end{equation}
where the $2\times2$ matrix $T$ describes
the coupling between Majorana modes on
different vortex rings. Squaring
Eq.~(\ref{SM_interTRSB}) gives
\begin{equation}
H_{\mathrm{eff}}^2=
\begin{pmatrix}
TT^\dagger&0\\
0&T^\dagger T
\end{pmatrix}.
\end{equation}
The four eigenenergies are therefore
\begin{equation}
E=\pm s_1,\quad\pm s_2,
\label{SM_singular}
\end{equation}
where $s_1$ and $s_2$ are the singular
values of $T$. Although chiral symmetry
forbids intraring hybridization, it does
not require $s_1=s_2$. For the parameters
used in Fig.~\ref{charge}(c), we obtain
$s_1\simeq3.4640\times10^{-5}$ and
$s_2\simeq4.0038\times10^{-5}$.
The small difference between the two positive
eigenenergies originates from the inequivalent
interring coupling amplitudes and is consistent
with the chiral symmetry protection of the
Majorana modes.

\subsection{Chiral index and topological
characterization}

The particle-hole symmetry $\mathcal C$,
magnetic rotation symmetry $\mathcal S$,
and chiral symmetry $\Gamma$ satisfy
\begin{equation}
    \mathcal C^2=+1,\qquad
    \mathcal S^2=+1,\qquad
    \Gamma^2=1.
\end{equation}
This symmetry algebra is analogous to that
of the Altland--Zirnbauer class BDI.
In the present system, both $\mathcal S$
and $\Gamma$ contain a spatial rotation.
The corresponding protection therefore
depends on the crystalline symmetry of
the vortex configuration.

For a Hamiltonian with chiral symmetry,
the difference between the numbers of
zero modes with opposite chiralities defines
an integer chiral index,
\begin{equation}
    \nu=n_+-n_-.
    \label{SM_index}
\end{equation}
To understand the stability of this index,
we choose a basis in which the chiral
operator is diagonal,
\begin{equation}
    \Gamma=
    \begin{pmatrix}
    \mathbb I&0\\
    0&-\mathbb I
    \end{pmatrix}.
\end{equation}
The anticommutation relation
$\{\Gamma,H\}=0$ then requires
\begin{equation}
    H=
    \begin{pmatrix}
    0&D\\
    D^\dagger&0
    \end{pmatrix}.
    \label{SM_offdiagonal}
\end{equation}
A positive-chirality zero mode belongs to
$\ker D^\dagger$, whereas a negative-chirality
zero mode belongs to $\ker D$. Consequently,
\begin{equation}
    \nu=\dim\ker D^\dagger-\dim\ker D.
    \label{SM_kernelindex}
\end{equation}
Zero modes of opposite chiralities can
hybridize and acquire finite energies in
pairs. Such a process changes $n_+$ and
$n_-$ by the same amount and leaves $\nu$
unchanged. The number of symmetry-protected
zero modes is therefore bounded from below
by $|\nu|$, provided that the chiral symmetry
and the isolation of the relevant defect
sector are maintained.

In the limit of negligible hybridization
between the two vortex rings, the numerical
chirality assignment in
Eq.~(\ref{SM_weightresults}) gives
\begin{equation}
\begin{aligned}
    \nu_A&=n_{A,+}-n_{A,-}=2,\\
    \nu_B&=n_{B,+}-n_{B,-}=-2.
\end{aligned}
\label{SM_ringindices}
\end{equation}
The absolute value of the chiral index
accounts for the two protected MZMs on
each vortex ring in this limit. The total
chiral index of the two-ring system is
\begin{equation}
    \nu_{\rm total}=\nu_A+\nu_B=0.
\end{equation}
Consequently, the global chiral symmetry
allows all four MZMs to acquire finite
energies through interring hybridization.
This is consistent with the finite-size
splitting observed in Fig.~\ref{charge}(c).

The linking number $\ell$ and the chiral
index $\nu$ characterize different aspects
of the vortex-ring bound states. The parity
of $\ell$ determines the boundary condition
of the propagating Majorana modes, whereas
$\nu$ characterizes the imbalance between
zero modes of opposite chiralities in the
decoupled defect limit. The chiral index
introduced here is a zero-mode index.
A bulk-defect correspondence formulated
in terms of a crystalline winding number
would require an additional construction
that accounts explicitly for the spatial
action of the magnetic rotation.

\bibliographystyle{apsrev4-2}
\bibliography{main_refs}

\end{document}